\documentclass[11pt,a4paper]{article}

\usepackage[a4paper,text={16.3cm,22cm}]{geometry}
\usepackage{amsmath,amsfonts,mathtools,braket,slashed,amssymb,bm,bbm,graphicx}
\usepackage[table,dvipsnames]{xcolor}
    \definecolor{Lightgray}{gray}{0.93}
\usepackage[labelfont=bf,width=0.95\textwidth]{caption}

\usepackage{jheppub}
\hypersetup{
    bookmarksnumbered=true,
    urlcolor=blue,
    linkbordercolor=red,
    citebordercolor=green,
    bookmarksopen=true
}

\allowdisplaybreaks

\numberwithin{equation}{section}

\newcommand{\spac}{{\hspace{0.3mm}}}
\newcommand{\nb}{{\bar{n}}}
\newcommand{\Cdot}{\!\cdot\!}
\newcommand{\dd}{\mathrm{d}}

\newcommand{\MITaff}{MIT Center for Theoretical Physics – a Leinweber Institute, Cambridge, MA 02139, USA}
\newcommand{\AECaff}{Albert Einstein Center for Fundamental Physics, Institut für Theoretische Physik, Universität Bern, Sidlerstrasse 5, CH-3012 Bern, Switzerland}
\newcommand{\CORNELLaff}{Department of Physics \& LEPP, Cornell University, Ithaca, NY 14853, USA}
\newcommand{\MAINZaff}{PRISMA$^{++}$ Cluster of Excellence \& Mainz Institute for Theoretical Physics, Johannes Gutenberg University, Staudingerweg 9, D-55128 Mainz, Germany}
\newcommand{\CERNaff}{CERN, Theoretical Physics Department, CH-1211 Geneva 23, Switzerland}

\title{Two-loop space-like splitting amplitudes from SCET}

\author[a]{Thomas Becher,}
\author[b]{Patrick Hager,}
\author[c,d]{Matthias Neubert,}
\author[e]{Dominik Schwienbacher}

\affiliation[a]{\AECaff}
\affiliation[b]{\CERNaff}
\affiliation[c]{\MAINZaff}
\affiliation[d]{\CORNELLaff}
\affiliation[e]{\MITaff}

\preprint{{\small CERN-TH-2026-321, MIT-CTP/6174, MITP-26-064}}

\abstract{
We derive the factorization-breaking contributions to the two-loop space-like splitting amplitudes within soft--collinear effective theory using a recently proposed formalism based on generalized collinear Wilson lines. At this order, factorization breaking arises from a small set of diagrams associated with Glauber limits of collinear contributions, obtained from the generalized Wilson lines, and a single diagram with a genuine Glauber exchange. We present results to all orders in the dimensional regulator $\epsilon$ for all splittings, finding agreement with Buccioni, Fang and Yan (2026) and reproducing the existing results for $\mathcal{N}=4$ supersymmetric Yang--Mills theory. Given the efficiency of the formalism, it is well suited for an extension to higher orders and for the resummation of factorization-breaking rapidity logarithms in hadron-collider amplitudes.
\vspace*{0.5cm}\\
}

\begin{document}
\notoc
\maketitle

\clearpage
\section{Introduction}\label{sec:introduction}

Factorization is a cornerstone in our understanding of modern physics. Its most familiar form, scale factorization, is a fundamental organizing principle of quantum field theory and a core principle of many other fields of physics as well. In the theory of the strong interactions in elementary-particle physics, QCD, scale factorization is an essential tool in separating short-distance effects of asymptotically free quarks and gluons from long-distance hadronic dynamics. While the former effects can be calculated perturbatively in QCD, long-distance phenomena are genuinely non-perturbative and must often be extracted from experimental data. 

In this context, other forms of factorization play an important role. An essential tool for describing scattering processes at high-energy hadron colliders is a stronger form of scale factorization called {\em PDF factorization}. It asserts that the cross section for the production of a final state $X$ in hadron--hadron collisions can be calculated by convoluting parton--parton cross sections for the production of the same final state with universal, i.e., process-independent, parton distribution functions (PDFs) describing the dynamics of partons inside the colliding hadrons, up to power corrections suppressed with the large energy scale of the collision. This framework underpins countless theoretical predictions for a wide class of hadron-collider observables by absorbing the non-perturbative structure of the incoming hadrons in the PDFs, separating it from the short-distance dynamics in perturbatively calculable partonic cross sections. While PDF factorization has strictly been proved only for the simplest hadron-collider process~\cite{Collins:1985ue,Collins:1988ig} -- the Drell--Yan process describing the inclusive production of a colorless final state accompanied by a hadronic final-state $X$ -- it is usually assumed that it holds for a much wider class of observables.

Collinear factorization denotes a feature of massless QCD amplitudes, which states that when two (or more) partons of an $(N+1)$-particle scattering amplitude become collinear, the amplitude can be written as a reduced $N$-particle scattering amplitude, in which the collinear pair is replaced by a ``parent parton'' of the same total color, times a splitting amplitude describing the splitting of the parent parton into the pair of partons. This relation receives power corrections suppressed by the small invariant mass of the pair divided by the hard scale of the process. Collinear factorization is called \emph{strict} when the splitting amplitude depends only on the kinematics and quantum numbers of the partons directly involved in the splitting. This universality is well established for time-like collinear splittings~\cite{Bern:1995ix,Catani:1998nv,Kosower:1999xi,Bern:2004cz,Feige:2014wja,Guan:2024hlf,Duhr:2025cye}, in which both collinear partons are in the final state of the scattering process, and the corresponding splitting amplitudes have been calculated to three-loop  order for the splitting into two collinear partons~\cite{Guan:2024hlf}. The notion of collinear factorization is an important ingredient in the proof of PDF factorization and underlies the DGLAP evolution of PDFs under variations of the factorization scale~\cite{Collins:1985ue,Collins:1988ig,Aybat:2008ct}.

Soft--collinear effective theory (SCET) provides a convenient framework for analyzing the soft and collinear dynamics in QCD scattering processes using the powerful tools of effective field theory~\cite{Bauer:2001yt,Bauer:2002nz,Beneke:2002ph,Beneke:2002ni}. Collinear Wilson lines describe the couplings of collinear gluons to the hard partons in the process, and soft Wilson lines encode the couplings of soft gluons to energetic partons moving along light-like directions $n_i$. For simple processes, such as event shapes measured in $e^+ e^-$ collisions, the collinear and soft modes can be factorized from each other at the Lagrangian level by means of field redefinitions, allowing one to express the corresponding cross sections as products of hard, collinear and soft functions.\footnote{For QED corrections, factorization breaking occurs even at lepton colliders~\cite{Hager:2026gwp}.}

Applying SCET to time-like collinear splittings at the amplitude level, in which both partons are emitted into the final state, the collinear Wilson lines of the daughter particles combine into a single collinear Wilson line of the parent particle, in accordance with collinear factorization. In space-like splittings, an initial-state parton emits a collinear particle into the final state before it undergoes a hard scattering. While the two collinear particles move along the same direction, one enters the hard interaction while the other propagates away from it. In SCET, the corresponding soft and collinear Wilson lines extend to past or future infinity, respectively, so the argument for combining them into a single Wilson line for the parent parton no longer applies, leading to a {\em breakdown of color coherence}. 
Virtual gluon exchange is sensitive to whether a parton is incoming or outgoing. In particular, Coulomb-like interactions known as Glauber-gluon exchanges can distinguish the two collinear legs, correlating their splitting with other partons in the scattering process. This leads to a non-universality of the splitting amplitudes and a {\em failure of strict collinear factorization}.
At one-loop order, the universality-breaking correlation appears as a complex phase that depends on the color charge of the other incoming parton~\cite{Catani:2011st}. 
At two-loop order and beyond, the splitting amplitude also becomes sensitive to the momenta of all non-collinear partons, including those in the final state, indicating kinematic factorization breaking. 
This dependence on the rest of the event violates strict collinear factorization and obstructs the separation of modes in rapidity. 

Whether the correlations induced by Glauber exchanges affect a physical cross section depends on the loop order and the nature of the measurement. 
In QCD, the two-loop factorization-breaking terms of a single unresolved emission cancel in the color-summed squared amplitude at N$^3$LO in perturbation theory~\cite{Forshaw:2012bi, Buccioni:2026mfg}.
However, their remnants become visible in more exclusive observables and give rise to intriguing effects, such as the appearance of super-leading logarithms in non-global jet observables at hadron colliders~\cite{Forshaw:2006fk,Forshaw:2008cq,Becher:2021zkk,Becher:2023mtx,Dasgupta:2025cgl,Schalch:2026xxk,Dasgupta:2026mlm}, modifications of the standard DGLAP evolution above the jet-veto scale in such processes~\cite{Becher:2023mtx,Becher:2025igg}, and coherence-violating logarithms in global jet observables at hadron colliders~\cite{Banfi:2025mra,Becher:2026kbr}. 
The systematic analysis of the theoretical and phenomenological implications of color-coherence violation has become a new frontier in contemporary theoretical physics~\cite{Banfi:2010xy,Forshaw:2021fxs,Banfi:2025mra,Becher:2026kbr}. Showing explicitly that PDF factorization still holds for these observables is highly non-trivial~\cite{Becher:2024kmk,Becher:2025igg}.

In the present work we extract the non-universal terms in space-like splitting amplitudes in SCET. 
The two-loop space-like splitting amplitudes were first obtained in $\mathcal{N}=4$ supersymmetric Yang--Mills theory~\cite{Henn:2024qjq} and subsequently in QCD~\cite{Buccioni:2026mfg} 
by resolving the collinear limit of specific two-loop five-point scattering amplitudes. 
This requires accurately controlling the asymptotic behavior of complicated multi-scale amplitudes to isolate the terms that survive in the collinear limit. 
Here, we present a direct calculation of the universality-breaking two-loop contributions from SCET.
We start from the reduced $N$-parton amplitude and construct its leading-power $(N+1)$-parton collinear limit by including the additional emission through effective-theory interactions. 
The detailed dynamics of the hard scattering is contained in the reduced amplitude, which can be left unspecified. 
This enables us to study the structure of soft and collinear limits directly at arbitrary hard multiplicity and to identify its universal features. 
For the case of space-like collinear splittings, our approach makes explicit how Glauber-gluon exchange introduces dependence on color charges and kinematics of the non-collinear partons, and it provides an easier handle on the calculation of these effects.

The SCET approach to collinear factorization violation was initially introduced in~\cite{Schwartz:2017nmr}, based on the SCET Glauber Lagrangian as developed in~\cite{Rothstein:2016bsq} and the leading rapidity-logarithmic contribution at two-loop order was recently derived in~\cite{Barcaro:2026dsd}.  
In this formulation, most of the Glauber diagrams yield contributions already accounted for by other momentum regions (soft or collinear), and these overlaps must be removed diagram by diagram by performing zero-bin subtractions.

An important step toward a direct SCET-based calculation of factorization-violating effects was the discovery of a {\em genuine Glauber kernel}~\cite{Becher:2024kmk,Becher:2026kbr}, which corresponds to a new class of ``hidden regions'' in the method of regions~\cite{Beneke:1997zp,Jantzen:2011nz,Jantzen:2012mw,Gardi:2026mcx}.
In the Feynman or Lee--Pomeransky representation~\cite{Lee:2013hzt} of loop integrals, the usual soft and collinear regions are obtained as endpoint singularities in the parameter integrations. Such singularities are associated with facets of the Newton polytope and are thus referred to as facet regions~\cite{Pak:2010pt}. 
A hidden region, in contrast, arises in the interior of the Feynman-parameter integration domain through a cancellation among different monomials~\cite{Heinrich:2021dbf,Ma:2023hrt,Gardi:2024axt,Ma:2026pjx}. The hidden-region contribution to space-like splitting amplitudes was discussed in~\cite{Becher:2026kbr} and using a method-of-regions approach it was shown that this part is responsible for the full kinematic dependence of the factorization-breaking part~\cite{Chen:2026dnj}. A second ingredient to the description of space-like splittings in SCET is a new form of the collinear Wilson line. It carefully implements the different $i0$-prescriptions for gluon interactions with incoming and outgoing energetic particles and  naturally accounts for the lowest-order factorization violation in space-like splittings~\cite{Becher:2026kbr}. In this work, we use this framework to derive the non-universal terms in the two-loop space-like splitting amplitude directly in SCET, for every partonic channel and to all orders in the dimensional regulator $\epsilon=(4-d)/2$.

Our formalism isolates the genuine Glauber contributions from the outset, avoiding the introduction of non-analytic regulators, and reducing the calculation to a substantially smaller set of diagrams free of zero-bin subtractions. 
We find exact agreement with the results reported in the revised version of~\cite{Buccioni:2026mfg}, including all dipole and tripole terms and the exact kinematic dependencies, and extend these results to all orders in $\epsilon$. As a cross-check, we also compute the result in QCD with $6+2\epsilon$ additional real scalars. 
Putting the fermions and scalars into the adjoint representation, we then reproduce the non-universal terms in the $g\to g$ splitting amplitude in $\mathcal{N}=4$ supersymmetric Yang--Mills theory from our results. 
Our approach can straightforwardly be extended to multi-parton collinear splittings. 
Our two-loop calculation illustrates that this framework for incorporating Glauber effects into SCET is highly efficient. 

\section{Splitting amplitudes from SCET}

SCET provides a convenient framework for the study of scattering amplitudes in collinear limits, and the splitting amplitudes arise naturally from multi-particle matrix elements of collinear fields. 
In the following, we will first review time-like collinear splitting before going over the modifications that arise for space-like splittings. 
The complications in the space-like case are related to Glauber physics, which manifests itself through two distinct effects. 
First of all, one needs to carefully distinguish incoming and outgoing Wilson lines, since collinear matrix elements pick up contributions associated with the poles of the Wilson-line propagators. 
These can be viewed as Glauber contributions but are fully contained in the collinear matrix elements.
On top of this, one encounters genuine Glauber effects starting at two-loop order. 
The genuine Glauber contributions transmit the scale from the collinear sector to the soft sector.
Through these two types of effects, the splitting amplitudes become sensitive to the underlying hard process, thus breaking strict collinear factorization.

\subsection{Time-like collinear splittings}

We consider a hard scattering process generating $N$ widely separated energetic jets and study the limit where multiple particles become collinear to each other. The small expansion parameter $\lambda$ relevant for collinear splittings is the squared invariant mass $P_c^2$ of these particles, defined as $\lambda^2 = P_c^2/Q^2$, with $Q^2$ the large momentum transfer between the jets. For each jet direction $i$, we introduce light-like reference vectors $n_i,\bar{n}_i$, with $n_i\cdot\nb_i=2$, where an $i$-collinear momentum has the scaling $(n_i\cdot p_{c_i},\bar{n}_i \cdot p_{c_i},p_{c_i\perp})\sim(\lambda^2,1,\lambda)\spac Q$.
Here, the transverse component is perpendicular to the directions $n_i,\bar{n}_i$.
The appropriate effective theory is SCET$_{\rm I}$, with soft momentum scaling as $l_{us}\sim(\lambda^2,\lambda^2,\lambda^2)\spac Q$ for all components. This is the natural scaling, since such soft emissions do not change the scaling of the particles in the splitting.

In SCET, the original QCD gauge transformation is realized as a semi-direct product of a soft background and $N$ independent collinear gauge symmetries of the individual $i$-collinear sectors.
The hard-scattering operators, called $N$-jet operators, must be invariant under these collinear gauge transformations as well as under the soft background symmetry.
The collinear building blocks are the gauge-invariant composite fields $\Phi_i \in \{\chi_i,\bar{\chi}_i,\mathcal{A}_{i\perp} \}$,
which are the elementary SCET fields dressed by collinear Wilson lines, i.e.,
\begin{align}\label{eq:buildingBlocks}
\chi_i(x) &=  W_{i}^\dagger(x)\spac\xi_i(x) \,, &  
\bar\chi_i(x) &= \bar\xi_i(x)\spac W_i(x) \,, &
\mathcal{A}_{i\perp}^\mu(x) &= W_{i}^\dagger(x)\spac [iD_{i\perp}^\mu  W_{i}(x)]\,,
\end{align}
with
\begin{equation}
\label{eq:QCDCollWilsonLine}
   W_{i}(x) = {\bf{P}}\exp\!\bigg[ i g_s\int_{-\infty}^0\!\dd s\: \bar n_i\Cdot A_i^{a}(x+s\spac\bar n_i)\,t^{a} \bigg] \,.
\end{equation}
The path-ordering prescription $\bf{P}$ is such that gauge fields with larger $s$ value stand to the left of those with smaller $s$ values. This Wilson line transforms as $W_i(x)\to U_i(x)W_i(x)$ under an $i$-collinear gauge transformation $U_i$.
Here, ${A}_i^{\mu,a}$ is the $n_i$-collinear gluon field and $D_{i\perp}^\mu$ the associated covariant derivative. The path from $-\infty$ to $0$ corresponds to using the $+i0$ prescription in the eikonal propagator with incoming momentum $k_i$. In applications of SCET to processes with time-like kinematics, such as $e^+e^- \to \mathrm{hadrons}$, the collinear matrix elements are independent of the choice of the $i0$ prescription in the eikonal collinear propagators, and it is customary to work with incoming Wilson lines. Physicswise, however, it is more natural to work with outgoing collinear Wilson lines
\begin{equation}
\label{eq:QCDCollWilsonLineOut}
   \overline{W}_{i}(x) = \overline{{\bf{P}}}\exp\!\bigg[ -i g_s\int_0^{\infty}\!\dd s\: \bar n_i\Cdot A_i^{a}(x+s\spac\bar n_i)\,t^{a} \bigg] \,.
\end{equation}
Here and below, a bar on a Wilson line indicates that it goes out to positive infinity. The inverse path-ordering prescription $\overline{\bf{P}}$ is defined such that gauge fields with smaller $s$ value stand to the left of those with larger ones. The outgoing Wilson lines have the same behavior under gauge transformations as \eqref{eq:QCDCollWilsonLine} and can be used to define gauge-invariant building blocks analogous to the ones in \eqref{eq:buildingBlocks}. For space-like splittings relevant at hadron colliders, a careful distinction of incoming and outgoing Wilson lines is necessary, as discussed below.

Placing the hard scattering at the origin and multiplying the leading-power $N$-jet operators $O_N$ by their respective Wilson coefficients $\mathcal{C}_N$ in color space, we get the effective $N$-jet Lagrangian
\begin{equation}
\label{eq:LeadingPowerNJet}
  {\mathcal L}_N= \int \dd t_1 \cdots \dd t_N\, \langle\spac O_N(\{\underline{t}\}) | {{\mathcal C}}_N(\{\underline{t}\},\mu) \spac\rangle \, ,  
\end{equation}
where $\{\underline{t}\}$ is the set formed by the $N$ integration variables $t_i$. The bra and ket states are related to the fields and Wilson coefficients through
the relations
\begin{align}\label{CSindices}
\langle O_N(\{\underline{t}\}) | \{\underline{\alpha}\},\{\underline{a}\} \rangle &=
\left(\Phi_1 \right)^{\alpha_1}_{a_1} ( t_1 \bar{n}_1)\cdots
\left(\Phi_N \right)^{\alpha_N}_{a_N} (t_N \bar{n}_N) \, , \nonumber \\
\langle \{\underline{\alpha}\},\{\underline{a}\} | \spac {{\mathcal C}_N}(\{\underline{t}\},\mu)\rangle &=  ({\mathcal C}_N)_{a_1 \cdots a_N}^{\alpha_1 \cdots \alpha_N} \left(t_1, \cdots, t_N, \mu  \right) \, ,
\end{align}
with the vectors $| \{\underline{\alpha}\},\{\underline{a}\} \rangle$ forming a complete and orthonormal basis in the color and helicity space. The integration over the $t_i$ is necessary because the SCET operators have to account for arbitrary derivatives associated with the large momentum components $\bar{n}_i\cdot p_i$. The Fourier-transformed Wilson coefficients $\tilde{\mathcal C}_N$ then depend only on these large momentum components.

The building blocks $\Phi_i$ are bra-vectors in color space, see \eqref{CSindices}. Soft and collinear Wilson lines therefore multiply these fields from the right. Denoting the original color-space field by $\phi_i$, the gauge-invariant combinations defined in \eqref{eq:buildingBlocks} take the common form
\begin{equation}\label{eq:buildingBlocksCS}
\Phi_i(x) = \phi_i(x) \overline{\bm{W}}_{\!i}(x)
\end{equation}
for an outgoing Wilson line 
\begin{equation}
\label{eq:Wilson_outCS}
   \overline{\bm{W}}_{\!i}(x) \equiv \overline{\bm{W}}_{\!i}[\bm{T}_i](x) = \overline{\bf{P}}\exp\!\bigg[-i g_s\int_0^{\infty}\!\dd s\: \bar n_i\Cdot A_i^{a}(x+s\spac\bar n_i)\,\bm{T}_i^{a} \bigg] \,.
\end{equation}
This is consistent with the color-space rule $\bm{T}_i^{a} \to t^{a}$ for an outgoing quark described by $\phi_i = \bar{\xi}_i$. For an incoming quark obtained from $\phi_i=\xi_i$, the rule $\bm{T}_i^{a} \to -(t^{a})^T$ yields the result in \eqref{eq:buildingBlocks}. Similarly, we can define an incoming line in color space as
\begin{equation}
\label{eq:Wilson_inCS}
   \bm{W}_{i}(x) \equiv \bm{W}_{i}[\bm{T}_i](x) = {\bf{P}}\exp\!\bigg[ i g_s\int_{-\infty}^0\!\dd s\: \bar n_i\Cdot A_i^{a}(x+s\spac\bar n_i)\,\bm{T}_i^{a} \bigg] \,.
\end{equation}
We have introduced the color generator $\bm{T}_i$ as an argument of the Wilson line, since below we will also encounter $i$-collinear Wilson lines with the color generators of other legs.

The one-particle matrix element of a $j$-collinear field with an $i$-collinear external state reads
\begin{equation}
    \langle q_i, b ,s | \left( \Phi_j \right)^\alpha_a (t_j \bar{n}_j)|0 \rangle = \delta_{ij}\spac \delta_{ab}\,e^{i t_i \bar{n}_i \cdot q_i}\spac  \bm{u}_j^\alpha(q_i, s)\,,
\end{equation}
where $\bm{u}_{j}^\alpha$ denotes the respective polarization vector or spinor for the particle associated with the field $\Phi_j$. For an outgoing quark, the relevant operator is $\overline{\chi}_j$, and $\bm{u}_j^\alpha$ is the outgoing quark spinor $\bar u^\alpha(q_i,s)$.

Computing an on-shell $N$-particle scattering amplitude $\mathcal{M}_N$ in both QCD and SCET, the matching condition then implies the relation
\begin{equation}\label{eq:ampvswilson}
| {{\mathcal M}}_N ( \{\underline{p}\}) \rangle = | \widetilde{{\mathcal C}}_N (\{\underline{p}\}) \rangle \times (\text{``spinors and polarization vectors''})\,.
\end{equation}
The Fourier-transformed SCET Wilson coefficients $\widetilde{{\mathcal C}}_N$ correspond to reduced amplitudes, with external spinors and polarization vectors stripped off. This relation is the starting point of the study of infrared singularities of QCD amplitudes from SCET~\cite{Becher:2009cu,Becher:2009qa}.

\begin{figure}
    \centering
    \includegraphics[width=0.3\linewidth]{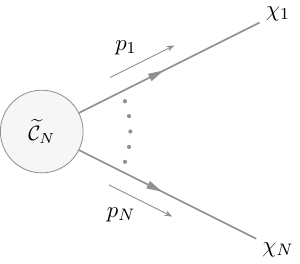}\hspace{2cm}
    \includegraphics[width=0.3\linewidth]{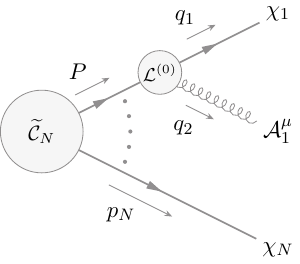}
    \caption{A diagram depicting the non-radiative matching for an all-outgoing $N$-point amplitude (left) and a contribution to the calculation of the splitting function (right).
    The $\chi_1,\dots,\chi_{N}$ denote the external collinear building blocks in different collinear sectors with momenta $p_1,\dots, p_N$ (outgoing), and $\widetilde{\mathcal{C}}_N$ is the hard matching coefficient. On the right, $\mathcal{L}^{(0)}$ denotes a leading-power insertion of the collinear Lagrangian, $P$ is the parent momentum, and $\mathcal{A}^\mu_1$ is the emitted gluon with collinear momentum $q_2$. This diagram contributes to the $q\to qg$ splitting.}
    \label{fig:CollSplittingTimelike}
\end{figure}

Including more than one particle in a single collinear sector immediately leads to the splitting amplitudes.
Crucially, the leading-power $N$-jet operator~\eqref{eq:LeadingPowerNJet} contains only a \emph{single} building block $\Phi_i$ per collinear sector, and adding further building blocks within a sector results in power suppression.
Therefore, collinear splittings at leading power are completely determined by  insertions of the collinear Lagrangian on external legs, as depicted in Figure~\ref{fig:CollSplittingTimelike}. 
Hence, the universality of the (time-like) leading-power splitting amplitudes is an immediate consequence of SCET power counting.

\begin{figure}
    \centering
    \includegraphics[width=0.62\linewidth]{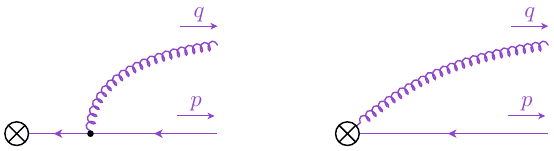}
    \caption{Tree-level diagrams for the time-like  $\bar{q}\to\bar{q}+g$ splitting. In the second diagram, the gluon is emitted from the collinear Wilson line denoted by the crossed circle.}
    \label{fig:qbarqbar_timelike}
\end{figure}

Consider $m$ outgoing momenta $q_1, \dots, q_m$ that are collinear to direction $i$. The splitting amplitudes are given by the matrix elements
\begin{equation}\label{eq:timelikeLowest}
    \langle q_1, \dots, q_m | \left( \Phi_i \right)^\alpha_a (0)| 0  \rangle = ({\bf Sp})^\alpha_a(q_1,\dots, q_m)\,,
\end{equation}
where we suppress the color and spin indices of the outgoing particles. As an explicit example, consider the collinear splitting $\bar{q}(P) \to \bar{q}(p) + g(q)$ at lowest order. Choosing $p_\perp=0$, we obtain 
\begin{align}\label{eq:timelikeLowestResult}
 ({\bf Sp}^{(0)})^\alpha_a(p,q) &= \langle p,b,s\, ; q,d,s^\prime |\, \chi^\alpha_a(0)\, | 0  \rangle \nonumber\\
 &=g_s\frac{\nb_i\Cdot P}{\nb_i\Cdot p \, n_i\Cdot q} \varepsilon^*_\mu(q,s^\prime) \bigg[-\frac{2q_\perp^\mu}{\nb_i\Cdot q}+\frac{\slashed{q}_\perp}{\nb_i\Cdot P}\gamma_\perp^\mu\bigg]\, (t^d)_{ab}\, v(p,s)\,.
\end{align}
The open Dirac index of the expression in the second line is $\alpha$, the index of the collinear field. Here and throughout this paper, we choose the physical polarization vectors $\varepsilon^*_\mu(q,\lambda)$ of the outgoing gluon to be transverse to $\bar{n}_i^\mu$. In general, there are two tree-level diagrams contributing to the splitting amplitude; one in which the gluon is emitted from the Wilson line, and a second one where it is emitted from the quark, as depicted in Figure~\ref{fig:qbarqbar_timelike}. With our choice of $\varepsilon^*_\mu(q,\lambda)$, the Wilson-line diagram in the figure vanishes. 

For time-like splittings, one typically factorizes off the spinor of the parent parton from the splitting function and views it as a mapping from the color space of the parent to the one of the daughters, i.e., one writes
\begin{equation}
    ({\bf Sp})^\alpha_a(q_1,\dots, q_m) = \sum_{s_P} {\bf Sp}(q_1,\dots, q_m)\, \bm{u}_i^\alpha(\hat{P},s_P) \,,
\end{equation}
with
\begin{equation}
\hat{P}^\mu = \bar{n}_i\cdot(q_1 + \dots + q_m)\,\frac{n_i^\mu}{2} .
\end{equation}
Performing on-shell matching for this configuration, one obtains the familiar relation
\begin{equation}\label{eq:scf}
| {{\mathcal M}}_{n-1+m} ( p_1, \dots, q_1 ,\dots, q_m, \dots ,p_N) \rangle = {\bf Sp}(q_1,\dots, q_m)\, | {{\mathcal M}}_{n} ( p_1, \dots, \hat{P}, \dots ,p_N) \rangle\,.
\end{equation}
In general, the different collinear sectors interact through ultrasoft exchanges, and to establish \eqref{eq:scf} one needs to show that there are no ultrasoft contributions to this matching relation. To see this, one performs the soft decoupling transformation, after which the $N$-jet operators take the form
\begin{equation}
{\mathcal L}_N= \int \dd t_1 \cdots \dd t_N\, \langle O^{(0)}_N(\{\underline{t}\}) | \overline{\mathbf{Y}}^\dagger_1(0) \cdots \overline{\mathbf{Y}}^\dagger_N(0) | \spac {{\mathcal C}_N}(\{\underline{t}\},\mu) \rangle \, ,
\end{equation}
where we have decoupled with outgoing ultrasoft Wilson lines $\overline{\mathbf{Y}}_i$. After decoupling, the ultrasoft and collinear sectors no longer interact, resulting in scaleless  ultrasoft matrix elements. This shows that, for time-like collinear limits, strict collinear factorization follows directly from SCET. Moreover, it has by now been proven that no additional modes arise in time-like scattering kinematics~\cite{Ma:2023hrt,Ma:2026pjx}. Combined with the derivation above, this establishes collinear factorization in the time-like case to all orders.

\subsection{SCET for space-like kinematics}

\begin{figure}
    \centering
    \includegraphics[width=0.4\linewidth]{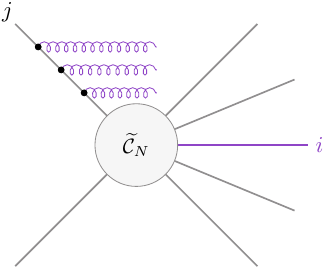}
    \caption{QCD diagram depicting $i$-collinear emissions (purple) from leg $j$. When matching to SCET, these emissions give rise to the Wilson lines $\bm{W}^\dagger_{i}[\bm{T}_j]$ for emissions from incoming legs $j$ and $\overline{\bm{W}}^\dagger_{\!i}[\bm{T}_j]$ for outgoing legs.}
    \label{fig:W_i_j_fig}
\end{figure}

In this section, we revisit the collinear Wilson lines and carefully distinguish the contributions from incoming and outgoing particles, which leads to the generalized structure proposed in~\cite{Becher:2026kbr}. The incoming and outgoing Wilson lines involve different $i0$ prescriptions in the associated eikonal propagators. To show that the $i0$ prescription indeed matters, we derive the factorization-breaking terms of the one-loop space-like splitting amplitudes, which can be traced to a single diagram for each channel within our formalism. In preparation for the two-loop computation carried out in the next section, we also provide the relevant Feynman vertex structures up to two-loop order. 

When analyzing $i$-collinear emissions from an incoming particle with charge $\bm{T}_j$, one finds that they build up an $i$-collinear Wilson line
\begin{equation}
\label{eq:Wilsonij_in}
   \bm{W}_{i}^\dagger[\bm{T}_j](x) = \overline{\bf{P}}\exp\!\bigg[ -i g_s\int_{-\infty}^0\!\dd s\: \bar n_i\Cdot A_i^{a}(x+s\spac\bar n_i)\,\bm{T}_j^{a} \bigg] \,,
\end{equation} 
see Figure~\ref{fig:W_i_j_fig} for illustration. Similarly, emissions from outgoing particles produce the Wilson line $\overline{\bm{W}}_{\!i}^\dagger[\bm{T}_j](x)$. The matching of QCD onto SCET yields the hermitian conjugates of \eqref{eq:Wilson_inCS} and \eqref{eq:Wilson_outCS}, because these Wilson lines multiply a $j$-collinear SCET field $\phi_j$ (with $j\ne i$), which is inert under $i$-collinear gauge transformations. The SCET field times the Wilson line, $\phi_j(x)\spac\overline{\bm{W}}^\dagger_{\!i}[\bm{T}_j](x)$, then transforms like an ordinary QCD field with charge $\bm{T}_j$. To account for these emissions, an $N$-jet operator in SCET must include one such Wilson line for each direction $j$, except the direction $i$ corresponding to the $i$-collinear field itself, whose emissions are obtained from the $i$-collinear Lagrangian. 

Assuming all fields generate outgoing particles, and combining the transformations of the fields $j\neq i$, one gets 
\begin{equation}\label{eq:WilsonCombine}
\prod_{j\neq i} \overline{\bm{W}}_{\!i}^\dagger[\bm{T}_j](x) =  \overline{\bm{W}}_{\!i}^\dagger\Big[\sum_{j\neq i}\bm{T}_j\Big](x) =  \overline{\bm{W}}_{\!i}\,.
\end{equation}
In the last step, we have applied the generators to the amplitude in \eqref{eq:LeadingPowerNJet} and used color conservation. This yields a minus sign and reverses the path ordering, which leads back to the Wilson line $\overline{\bm{W}}_{\!i}$ defined in \eqref{eq:Wilson_outCS}. The Wilson lines combine in such a way that one obtains the gauge-invariant building block in \eqref{eq:buildingBlocksCS}.

However, in processes with both incoming and outgoing particles, we obtain both incoming and outgoing Wilson lines. While the combination of the $i$-collinear field and the Wilson lines from the other legs is gauge invariant, we can no longer combine them into a single Wilson line as in \eqref{eq:WilsonCombine}. Instead, we are left with the combination
\begin{equation}\label{eq:WilsonCorrect}
\prod_{j\neq i} \bm{W}^\dagger_{i}[\bm{T}_j](x) \prod_{k\neq i} \overline{\bm{W}}^\dagger_{\!i}[\bm{T}_k](x)\,,
\end{equation}
 where $k$ refers to outgoing and $j$ to incoming legs. To bring this into a more convenient form, we introduce a new gauge-invariant building block which converts an incoming Wilson line into an outgoing one
 \begin{equation}
\bm{W}^\dagger_{i}[\bm{T}_j](x) = \bm{G}_{i,j}(x)\, \overline{\bm{W}}^\dagger_{\!i}[\bm{T}_j](x)\,.
\end{equation}
As is obvious from this definition, this {\em Glauber Wilson line\/} is given by
\begin{equation}\label{eq:GlauberWilson}
\bm{G}_{i,j}(x) =   \bm{W}^\dagger_{i}[\bm{T}_j](x)\, \overline{\bm{W}}_{\!i}[\bm{T}_j](x) =  \overline{{\bf{P}}}\exp\!\bigg[ -i g_s\int_{-\infty}^{\infty}\dd s\:\bar n_i\Cdot A_i^{a}(x+s\spac\bar n_i)\,\bm{T}_j^{a} \bigg] \,.
\end{equation}
With this, we can write the combination \eqref{eq:WilsonCorrect} in the form
\begin{equation}\label{eq:WilsonCorrectAlt}
\prod_{j\neq i} \bm{W}^\dagger_{i}[\bm{T}_j](x) \prod_{k\neq i} \overline{\bm{W}}^\dagger_{\!i}[\bm{T}_k](x) = \prod_{j\neq i}\bm{G}_{i,j}(x) \, \overline{\bm{W}}^\dagger_{\!i}\Big[\sum_{\ell\neq i}\bm{T}_\ell\Big] = \overline{\bm{W}}_{\!i} \prod_{j\neq i}\bm{G}_{i,j}(x) \,,
\end{equation}
where the $\ell$ runs over all legs. For a $1+2 \to m $ process, the space-like splitting function  for leg $1$ will involve the matrix element
\begin{equation}\label{eq:spacelikeG}
  \langle q,d,s' | \left(\Phi_1(0) \,\bm{G}_{1,2}(0)\right)^\alpha_a |p,b,s  \rangle = ({\bf Sp})^\alpha_a(p,q) + \mathcal{O}(\alpha_s^2) \,,
\end{equation}
which through $\bm{G}_{1,2}$ explicitly depends on $\bm{T}_2$, the color of the other incoming particle. This dependence on the color of a particle not involved in the splitting breaks strict collinear factorization. Below, we will show that the contribution involving $\bm{G}_{1,2}$ corresponds to a single Feynman diagram at one-loop order, which fully reproduces the factorization-breaking part of the splitting amplitudes at this order. 

\begin{figure}
    \centering
    \includegraphics{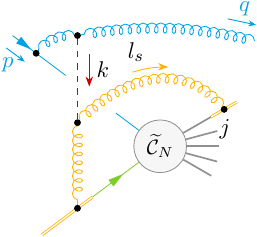}
    \caption{The genuine Glauber contribution to the diagonal $q\to q$ splitting. This diagram also requires an additional regulator.}
    \label{fig:qq_genuine}
\end{figure}

At two-loop order, a second ingredient enters. In addition to the Glauber limits of collinear matrix elements from the $\bm{G}_{i,j}$ Wilson lines, {\em genuine Glauber contributions\/} arise~\cite{Becher:2026kbr}, as illustrated in  Figure~\ref{fig:qq_genuine}.  The characteristic scaling of the Glauber mode with $(n_i\cdot k,\bar{n}_i\cdot k,k_{\perp})\sim(\lambda^2,\lambda,\lambda)\spac Q$ allows for interactions between collinear and soft particles via  transverse-momentum exchange.\footnote{This is the Glauber scaling for collinear--soft interactions. Other scalings between anti-collinear--soft and anti-collinear--collinear are also viable.} Glauber propagators are  expanded as $k^2=k_\perp^2+\mathcal{O}(\lambda^3)$, leading to a potential-like interaction. 

In the presence of genuine Glauber exchanges, soft loops with $l_{s}\sim(\lambda,\lambda,\lambda)\spac Q$ are no longer scaleless. The effective theory involving these modes is usually referred to as SCET$_{\mathrm{II}}$ and involves soft Wilson lines\footnote{Note, however, that we still have ultrasoft modes in this theory.}
\begin{equation}
    \bm{S}^\dagger(\{\underline{n}\}) \equiv \mathbf{S}^\dagger_1(0)\,  \mathbf{S}^\dagger_2(0)\, \overline{ \mathbf{S}}^\dagger_3(0)\cdots\overline{ \mathbf{S}}^\dagger_n(0)\,,
\end{equation}
where we assumed that particles 1 and 2 are incoming and the rest outgoing.  The barred Wilson lines again arise from outgoing particles. The incoming and outgoing soft Wilson lines are defined as in \eqref{eq:Wilson_inCS} and \eqref{eq:Wilson_outCS}, respectively, but with a soft field in place of the $i$-collinear field and $\nb_i\leftrightarrow n_i$. In the presence of the soft Wilson lines, the splitting-function matrix element in \eqref{eq:spacelikeG} needs to be generalized to
\begin{equation}\label{eq:spacelikeCorr}
  \langle q,d,s' | \left(\Phi_1(0)\, \bm{G}_{1,2}(0)\, \bm{S}^\dagger(\{\underline{n}\}) \right)^\alpha_a    |p,b,s  \rangle = ({\bf Sp})^\alpha_a(p,q,\underline{n}) + \mathcal{O}(\alpha_s^3)\,.
\end{equation}
Through genuine Glauber exchanges the amplitude now depends on the colors of \emph{all\/} particles, as well as on their directions. That this kinematic dependence only arises through the genuine (hidden region) Glauber contribution has been stressed in~\cite{Chen:2026dnj}, in which this contribution was extracted from a method-of-regions expansion of QCD diagrams. There are two possible complications. First, at higher loop orders, Glauber contributions could potentially also induce loop corrections involving the other collinear fields. If this were the case, the splitting functions would also depend on the \emph{energies and spins\/} of the particles not involved in the splitting, amounting to a complete breakdown of collinear factorization. Second, Glauber exchanges could induce additional modes at higher orders, just as they induce the soft modes at two-loop order. Indeed, at the level of the loop integrals, it has been argued that the space-like limit involves an infinite cascade of modes~\cite{Ma:2023hrt,Gardi:2024axt,Ma:2026pjx}. Whether these indeed contribute to physical cross sections at leading power is an open question. An example where a cascade of modes exists but does not contribute at leading power was studied recently in~\cite{Schnubel:2026gee}.

In principle, flipping the two incoming Wilson lines also modifies the Wilson lines of outgoing partons. In these cases, however, no factorization breaking at the two-loop level occurs. Due to the time-like splitting kinematics, the integration contour can be closed without picking up a residue from the Glauber limit. This has been explicitly verified by a method-of-regions analysis for the one-loop case and also holds true at two-loop order. While modifications could occur at even higher loop order, they are unlikely to appear: From a physical point of view, Glauber exchanges mediate instantaneous interactions in light-cone time. While they can connect partons before the hard interaction occurs, they should not be able to connect to outgoing lines after the hard scattering has occurred. It would also be peculiar if time-like splittings were modified at higher-loop order just due to the presence of incoming partons in the (perhaps distant) past.

\begin{figure}
    \centering
    \includegraphics{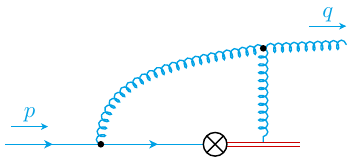}
    \caption{The only one-loop contribution to the factorization-breaking terms, arising from the generalized Wilson line $\bm{G}$ shown in red. The circled cross indicates the collinear quark field together with its outgoing Wilson line.}
    \label{fig:qq_oneloop}
\end{figure}

\subsection{Feynman rules for \boldmath $G$\unboldmath$_{1,2}$ and factorization breaking at one-loop order}

To compute the factorization-breaking part of the splitting amplitudes, we need Feynman rules for the Glauber Wilson line $\bm{G}_{1,2}$, given by a product of two Wilson lines which differ only by their $i0$ prescriptions, see \eqref{eq:GlauberWilson}. The associated Feynman rule for a single emission from  $\bm{G}_{1,2}$ is
\begin{equation}
\vcenter{\hbox{\includegraphics[height=2cm]{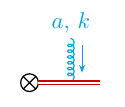}}} \mathrel{\hat{=}} -2\pi i\, g_s\, \mathbf T_2^{a}\; \bar n_\mu\; \delta(\bar n\cdot k) \,.
\end{equation}
For simplicity, we write $n\equiv n_1$ and $\nb= \bar{n}_1$ for initial-state particle~$1$. The presence of the $\delta$-distribution implies that in a collinear loop integral over $k$ the large momentum component is set to zero, thus pushing the integral into the Glauber limit, where only the transverse momentum can propagate. To showcase the use of this generalized Wilson line, let us consider the space-like splitting $q(p)\to q(P) + g(q)$, which in traditional PDF notation is referred to as the $q\to q$ splitting.

With our choice $\bar{n}\cdot\varepsilon^*(q)=0$, none of the Wilson lines in \eqref{eq:spacelikeCorr} contribute at tree level, so that the splitting function at lowest order is obtained as 
\begin{align}\label{eq:spacelikeLowest}
 {\bf Sp}^{(0)}_{q\to q}(p,q) &= \langle q,d,\lambda |\, \chi_a^\alpha(0)\, | p,b,s  \rangle \nonumber\\
 &=g_s\spac\frac{\nb\Cdot (p-q)}{\nb\Cdot p\,n\Cdot q}\spac \varepsilon^*_\mu(q) \bigg[-\frac{2q_\perp^\mu}{\nb\Cdot q}-\frac{\slashed{q}_\perp}{\nb\Cdot (p-q)}\spac\gamma_\perp^\mu\bigg]\, t^d\spac u(p) \, .
\end{align}
We give the result in the second line in standard Feynman-diagram notation which suppresses some of the indices written out explicitly in \eqref{eq:timelikeLowestResult}. It is obvious that the matrix element in the first line of \eqref{eq:spacelikeLowest} can be obtained by crossing the antiquark in \eqref{eq:timelikeLowestResult} from the final state into the initial state. The Glauber contributions to \eqref{eq:spacelikeCorr}, both genuine and from $\bm{G}_{1,2}$, entering at higher orders break this crossing symmetry.

Next, we turn to the one-loop correction, focusing specifically on the factorization-breaking terms generated by the Glauber Wilson line. The single diagram contributing is shown in Figure~\ref{fig:qq_oneloop} and is given by
\begin{align}
      \Delta { \bf{Sp}}_{q\to q}^{(1)}&= ig_s^2\tilde{\mu}^{2\epsilon}\int\frac{\dd^{d}k}{(2\pi)^d}\frac{\nb\Cdot(p-q)}{-(p-q-k)^2-i0}\bigg[n_\nu-\frac{\slashed{q}_\perp+\slashed{k}_\perp}{\nb\Cdot(p-q)}\gamma_{\perp\nu}\bigg]\, u(p)\, \varepsilon^*_\mu(q)  \\
     &\times \left(-2\spac\nb\Cdot q \spac g_{\perp}^{\mu\nu}+2\spac\nb^\nu (q_\perp+k_{\perp})^\mu\right)g_s\bm{T}_2^c t^b f^{dbc} \frac{1}{(q+k)^2+i0}\frac{i}{k_{\perp}^2+i0}(-2i\pi)\delta(\bar{n}\Cdot k)\, ,\nonumber
\end{align}
where $\tilde\mu^2 = \mu^2e^{\gamma_E}/(4\pi)$ is the usual $\overline{\mathrm{MS}}$ scale.
The integral over the large component can be performed via the $\delta$-distribution, the small component's integral can be performed using residues and the only remaining transverse integral has a bubble topology. Evaluating these integrals leads to the following result for the factorization-breaking part at one loop
\begin{align}
\label{eq:splitting_one_loop_qq}
    \Delta { \bf{Sp}}_{q\to q}^{(1)}&= g_s^3\tilde{\mu}^{2\epsilon}\frac{1}{2\spac \epsilon}\frac{\Gamma(1+\epsilon)}{\nb\Cdot p}\frac{1}{(4\pi)^{1-\epsilon}}\frac{\Gamma(1-\epsilon)^2}{(-q_\perp^2)^{1+\epsilon}\Gamma(1-2\epsilon)}\nb\Cdot(p-q)\nonumber\\
     &\quad\times \varepsilon^*_\mu(q)\,\bigg[4q_\perp^\mu+2\nb\Cdot q\frac{\slashed{q}_\perp}{\nb\Cdot(p-q)}\gamma_\perp^\mu\bigg]\, u(p)\,\bm{T}_2^c t^b f^{dbc}\, .
\end{align}
Rewriting the transverse components as $q_\perp^2=-\nb\cdot q \spac n\cdot q$ we find more generally
\begin{equation}
\label{eq:one_loop_splitting_general}
 \Delta{ \bf{Sp}}_{q\to q}^{(1)}=  i\alpha_s\frac{1}{(4\pi)^{-\epsilon}}\frac{\tilde{\mu}^{2\epsilon}}{(\nb \Cdot q\, n\Cdot q)^{\epsilon}}  \frac{\Gamma(1+\epsilon)\Gamma(1-\epsilon)\Gamma(-\epsilon)}{\Gamma(1-2\epsilon)}\,\bm{T}_{\textrm{em}}\!\cdot\bm{T}_2\, { \bf{Sp}}_{q\to q}^{(0)}\, ,
\end{equation}
where $\bm{T}_{\textrm{em}}$ is the color operator on the outgoing gluon connecting the splitting function and $\bm{T}_2$. The product $\bm{T}_{\textrm{em}}\!\cdot\bm{T}_2$ is defined as 
\begin{equation}
    \bm{T}_{\textrm{em}}\!\cdot\bm{T}_2= \big(\bm{T}_{\textrm{em}}^c\big)_{db}\big(\bm{T}_2^c\big)_{ef}
\end{equation}
with indices $b,d$ connecting to the splitting function and emitted parton, while indices $e,f$ are connected to the hard amplitude and the incoming $2$-collinear field. The complete result for the space-like splitting function is obtained by applying crossing symmetry $p\to -p$  to the time-like one-loop splitting function $\bar{q}(P) \to \bar{q}(p)+ g(q)$ and  adding the factorization-breaking term $\Delta{ \bf{Sp}}_{q\to q}^{(1)}$.

These are exactly the factorization-breaking terms of the one-loop space-like splitting functions, which, in our case, emerge from a single diagram. All other channels feature the same topology and result in the same structure as~\eqref{eq:one_loop_splitting_general}. Notably, as the Wilson-line formalism is agnostic to the number of outgoing partons, and incoming partons only contribute through their color, the above result is valid for any $n\to m $ amplitude, with a space-like splitting. This only requires the change of $\bm{T}_2\to\sum_{i\neq 1}\bm{T}_i$, with $i$ summing over incoming legs only.

For the two-loop computation in the next section, we also need the double-emission Feynman rule of the Glauber Wilson line $\bm{G}_{1,2}$. It takes the form
\begin{align}
\vcenter{\hbox{\includegraphics[height=2cm]{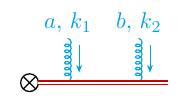}}} \mathrel{\hat{=}} -2\pi i\, g_s^2\; \bar n_{\mu_1}\bar n_{\mu_2}\;
  \delta\big(\bar n\Cdot(k_1+k_2)\big)
  \left[\frac{\mathbf T_2^{a}\mathbf T_2^{b}}{\bar n\Cdot k_1+i0}
       +\frac{\mathbf T_2^{b}\mathbf T_2^{a}}{\bar n\Cdot k_2+i0}\right] ,
\end{align}
which can be rewritten into an antisymmetric and a symmetric part as
\begin{align}
   &-2\pi i\, g_s^2\; \bar n_{\mu_1}\bar n_{\mu_2}\;
  \delta\big(\bar n\Cdot(k_1+k_2)\big)
  \left[\frac{\mathbf T_2^{a}\mathbf T_2^{b}}{\bar n\Cdot k_1+i0}
       +\frac{\mathbf T_2^{b}\mathbf T_2^{a}}{\bar n\Cdot k_2+i0}\right]\nonumber\\
       &=-\pi\, g_s^2\, \bar n_{\mu_1}\bar n_{\mu_2}\, \delta\big(\bar n\Cdot(k_1+k_2)\big)\,
   f^{abe}\,\mathbf T_2^{e}
   \Big[\frac{1}{\bar n\Cdot k_2+i0}-\frac{1}{\bar n\Cdot k_1+i0}\Big]\nonumber\\
 &  \quad\spac - 2\pi^2 g_s^2\, \bar n_{\mu_1}\bar n_{\mu_2}\, \delta(\bar n\Cdot k_1)\,\delta(\bar n\Cdot k_2)\,
   \{\mathbf T_2^{a},\mathbf T_2^{b}\}\,.
\end{align}
In this case the combined large momentum of the two emissions has to be in the Glauber limit: For the antisymmetric part, these particles both remain collinear, while the symmetric part forces both gluons simultaneously into the Glauber limit. It is a general feature of the Glauber Wilson line that the combined large momentum component is guaranteed to vanish. Individual large momentum components can be non-zero.
In the formalism of~\cite{Rothstein:2016bsq}, these interactions are part of the Glauber Lagrangian, where they appear as Wilson-line contributions. A key advantage of our prescription is then that it avoids zero-bin subtractions altogether. The Glauber-like contributions contained in the generalized Wilson lines are collinear limits rather than genuine Glauber modes. Therefore, no deformation of soft or Glauber limits is required. The genuine Glauber contributions are included separately. Moreover, all contributions are well-defined without a non-analytic regulator. At most an analytic regulator is needed, as in our two-loop calculation, which greatly simplifies higher-order computations compared to standard formulations.

\section{Two-loop calculation}

We begin by generating all contributing diagrams in each channel. Since a factorization-breaking term can only arise from a genuine Glauber exchange or from an attachment to the generalized Wilson line, and both mechanisms require a space-like splitting, only diagrams containing such a splitting need to be kept. In SCET, this criterion eliminates diagrams with on-shell emissions from the collinear Wilson lines.  Their contribution vanishes identically: the Glauber poles, or respectively the limits of the collinear Wilson line, all lie in the same complex half-plane, so the contour can be closed in the opposite half-plane. More generally, we discard any diagram in which all Glauber poles lie in the same half-plane. On-shell emissions from a generalized Wilson line are not possible, as Glauber limits are inherently off-shell. After these reductions, about 25 diagrams remain per channel, with slightly more in the diagonal gluon channel and slightly fewer in the quark channels.

\begin{figure}
    \centering
    \includegraphics[width=1\linewidth]{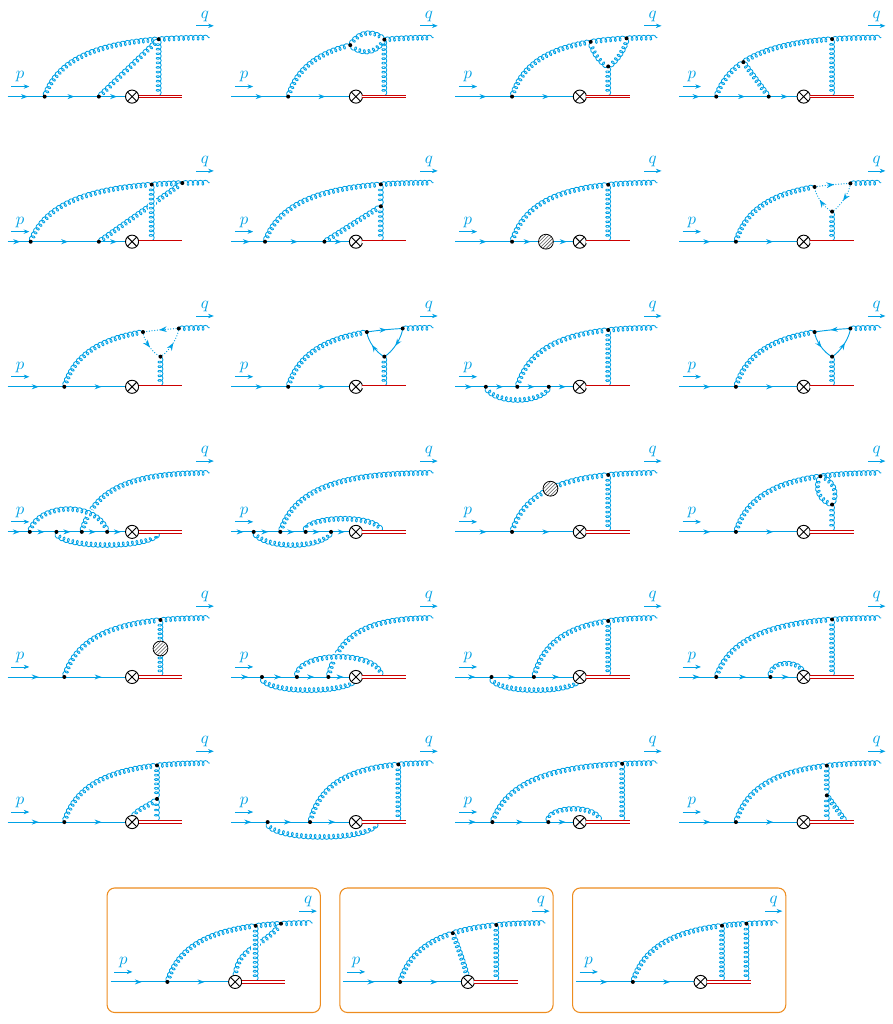}
    \caption{Diagrams contributing to the dipole terms in the $q\to q$ splitting. Depicted are only diagrams with at least one contribution from the generalized Wilson line.
    Orange frames mark diagrams that require the analytic regulator. Gray blobs denote self-energy insertions.} 
    \label{fig:qq_typeABC}
\end{figure}

The diagrams can be roughly divided into three different categories. The first comprises all diagrams that are well-defined in dimensional regularization, although when the momenta are decomposed into light-cone components, the transverse integrals may need to be carried out first. These diagrams are depicted in Figure~\ref{fig:qq_typeABC}.

Next, we consider diagrams that require an analytic regulator. These are marked with an orange frame in Figure~\ref{fig:qq_typeABC} and each features two emissions from the on-shell gluon, and either a single emission from the original Wilson line or a double emission from the generalized one. For these diagrams, we raise the propagator between the two emissions to the power $1+\alpha$. To keep the mass dimension fixed, we also introduce a rapidity scale $\nu$.This prescription is motivated by regulating the full QCD diagram in the same way, before performing the expansion by regions; in practice, however, it is implemented directly at the level of the EFT integrands. At the level of the Feynman vertices, this procedure is similar to the one proposed in~\cite{Gao:2024qsg} for the Glauber vertices. Our choice of analytic regulator, however, simplifies the analytic continuation and facilitates the calculation at higher loop orders. The starting expression for, e.g., the 25th diagram (the left-most framed diagram) in Figure~\ref{fig:qq_typeABC} then becomes
\begin{align}
  \Delta{ \bf{Sp}}_{\mathrm{25}}={}&-4\pi i\,(4\pi)^4\Big(\frac{\alpha_s}{4\pi}\Big)^2g_s\, \tilde{\mu}^{4\epsilon}\;
  f^{dbc}f^{ace}\;t^b\,t^e\,\mathbf T_2^a\int\!\frac{\dd^dk}{(2\pi)^d}\int\!\frac{\dd^dl}{(2\pi)^d}\;\delta(\bar n\Cdot k)\nonumber\\
  &\times\frac{\nu^{2\alpha}\,\big(-(q+l)^2-i0\big)^{-1-\alpha}}{\big(k^2+i0\big)\big(l^2+i0\big)\big(\bar n\Cdot l-i0\big)\big((q+k+l)^2+i0\big)
  \big((p-q-k-l)^2+i0\big)}\nonumber\\
  &\times\Big\{\bar n\Cdot(q+l)\;\bar n\Cdot(2q+l)\Big[\big(\slashed q_\perp+\slashed k_\perp+\slashed l_\perp\big)\slashed\varepsilon_\perp^*(q)
  -\bar n\Cdot(p-q-l)\;n\Cdot\varepsilon^*(q)\Big]\nonumber\\
  &\qquad+\bar n\Cdot(p-q-l)\Big[2\,l\Cdot\varepsilon^*(q)\;\bar n\Cdot(q+l)+\bar n\Cdot(2q+l)\;(2k+l)\Cdot\varepsilon^*(q)\Big]\Big\}\,u(p)\,,
\label{eq:qqB3-start}
\end{align}
where we used Feynman gauge for the internal gluon propagators. The color index $d$ connects to the outgoing on-shell gluon. Throughout the paper, we choose $\nb\cdot\varepsilon^*(q)=0$. Note that the propagator between the two emissions, carrying momentum $q+l$ is raised to the power $1+\alpha$.

\begin{figure}
    \centering
    \includegraphics{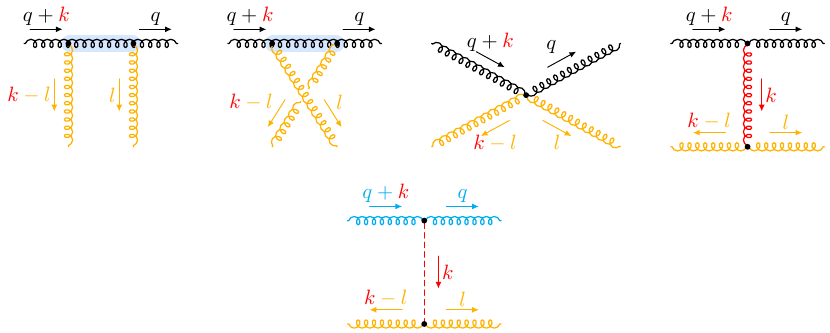}
    \caption{Matching of QCD (upper four diagrams) onto the effective theory (lower diagram). The regulated propagators are shown with a light blue background.}
    \label{fig:QCD_matching}
\end{figure}

Next, we consider genuine Glauber contributions: At two-loop order, these consist of only a single diagram per channel, see, e.g., Figure~\ref{fig:qq_genuine}.
The genuine Glauber exchange is depicted as a red line, and the soft contributions are shown in orange. 
Although the soft loop would by itself be scaleless, the Glauber exchange connects the regions and thereby introduces a scale into the subloop. This is the only diagram that breaks factorization in both its kinematics and its Lorentz structure, and the only one combining three different directions. It therefore provides the sole contribution to the angle-dependent kinematics as well as to the tripole terms of the space-like splitting function. In full QCD, this diagram comprises four distinct contributions, which are combined into a single diagram in SCET~\cite{Rothstein:2016bsq}, as shown in Figure~\ref{fig:QCD_matching}. 

For our regularization, we obtain the genuine Glauber vertex by matching the four QCD diagrams depicted in the upper panel of Figure~\ref{fig:QCD_matching}, regulated as before, to the EFT vertex in the lower panel.
The starting expression for the genuine Glauber diagram in Figure~\ref{fig:qq_genuine} is then given by
\begin{align}
   \Delta{ \bf{Sp}}^{\mathrm{gg}}_{q\to q}&=4\,(4\pi)^4\Big(\frac{\alpha_s}{4\pi}\Big)^2g_s\,\tilde{\mu}^{4\epsilon}\;\bar n\Cdot p
  \sum_{j\neq1,2}\mathbf T_2^a\,\mathbf T_j^b\;t^e  \int\!\frac{\dd^dk}{(2\pi)^d}\int\!\frac{\dd^dl}{(2\pi)^d}\\
  &\quad\times\frac{S(q+k)}{k_\perp^2\,\big((q+k)^2+i0\big)\big((p-q-k)^2+i0\big)\big((l-k)^2+i0\big)\big(\bar n\Cdot(l-k)-i0\big)}\nonumber\\
  &\quad\times\frac{1}{\big(l^2+i0\big)\big(-n_j\Cdot l+i0\big)}\Bigg\{f^{abc}f^{cde}\bigg[(k-l)_\perp\Cdot n_{j\perp} 
  +\frac{n\Cdot n_j}{2\,n\Cdot l}\Big(l_\perp^2+(l-k)_\perp^2\Big)\bigg]
  \nonumber\\
  &\qquad+\frac{n\Cdot n_j\,\bar n\Cdot q}{2}\,k_\perp^2\,\nu^{2\alpha}\bigg[\frac{f^{bdg}f^{age}}{\big(-\bar n\Cdot q\;n\Cdot l-i0\big)^{1+\alpha}}
  \!+\frac{f^{adg}f^{bge}}{\big(\bar n\Cdot q\;n\Cdot l-i0\big)^{1+\alpha}}\bigg]\!\Bigg\}\,,\nonumber
\label{eq:gen-qq-start}
\end{align}
with $S(v)$ given by
\begin{equation}
\label{eq:definition_Sv}
  S(v)\equiv-\big(\slashed v_\perp\,\slashed\varepsilon_\perp^*+z\,\slashed\varepsilon^*_\perp\slashed v_\perp\big)\,u(p)\,,
\end{equation}
where $z=\nb\cdot (p-q)/(\nb\cdot p)$ is momentum fraction entering the hard collision.

\begin{figure}
    \centering
    \includegraphics{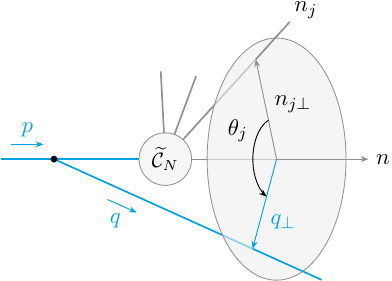}
    \caption{Kinematics of the genuine Glauber contribution to the splitting functions. Through Glauber exchange, the splitting function becomes sensitive to $n_{j\perp}$, the transverse part of the direction of outgoing hard parton $j$.}
    \label{fig:kinematics_angle}
\end{figure}

In evaluating the genuine Glauber contribution, we chose $n_2=\bar{n}_1 \equiv \bar{n}$. Performing the integrals is not an easy task. One can first integrate over Glauber light-cone components, and then use that $n\cdot l>0$ for a non-vanishing result. This allows for an easy computation of the residue at the pole in $\bar{n}\cdot l $. We are then left with the integrals over the transverse components of both the Glauber and soft loop momenta, as well as the $n\cdot l$ integral. Shifting the transverse soft component leaves us with a massless bubble term, after which the $n\cdot l>0$ integral can be performed. 
Evaluating the last transverse integral and expanding first in $\alpha$ and then in $\epsilon$ yields 
\begin{align}
 \Delta{ \bf{Sp}}_{q\to q}^{\mathrm{gg}}&=4\pi i\Big(\frac{\alpha_s}{4\pi}\Big)^{2}\Big(\frac{\mu^2}{-q_\perp^2}\Big)^{2\epsilon}\,\frac{g_s}{-q_\perp^2}\,
  \sum_{j\neq1,2}\mathbf T_2^a\,\mathbf T_j^b\;\bigg\{\big[t^d,[t^a,t^b]\big]\nonumber\\
  &\qquad\times\bigg[\bigg(\frac{2}{\alpha}\Big(\frac{1}{\epsilon^2}-\zeta_2\Big)
  \bigg(\frac{\nu^2}{\bar n\Cdot q\,\sqrt{-q_\perp^2}}\sqrt{\frac{\bar n\Cdot n_j}{n\Cdot n_j}}\bigg)^{\!\alpha}
  -\frac{3}{2\epsilon^3}+\frac{3\zeta_2}{2\epsilon}+4\zeta_3\bigg)S(q)\nonumber\\
  &\qquad\quad+\frac{8}{3}\,\theta_j\big(\pi^2-\theta_j^2\big)\bigg(\frac{1}{\sin\theta_j}\sqrt{\frac{q_\perp^2}{n_{j\perp}^2}}\;S(n_{j})
  -\cot\theta_j\,S(q)\bigg)\bigg]\nonumber\\
  &\qquad-2\pi i\Big(\frac{1}{\epsilon^2}-\zeta_2\Big)\,\big[[t^d,t^b],t^a\big]\,S(q)\bigg\}+\mathcal O(\epsilon)+\mathcal O(\alpha)\,,
\label{eq:gen-qq}
\end{align}
where $\theta_j\in(0,\pi)$ is the angle between $\vec q_\perp$ and $\vec n_{j\perp}$ with $\cos\theta_j=-q_\perp\!\cdot n_{j\perp}/\sqrt{q_\perp^2\,n_{j\perp}^2}$.  An illustration of the kinematics is shown in Figure~\ref{fig:kinematics_angle}. The transverse component is defined with respect to the two incoming partons, also for $n_{j\perp}$.

To evaluate the diagrams shown in Figure~\ref{fig:qq_typeABC}, we used \textrm{FeynCalc}~\cite{Shtabovenko:2016sxi, Shtabovenko:2020gxv, Shtabovenko:2023idz}. The evaluation of the resulting Feynman integrals proceeds similarly to the genuine Glauber diagram discussed above. While the Glauber limit of the collinear line substantially simplifies the resulting integrals, they remain non-trivial. When assuming the Glauber limit first, care has to be taken when using residues. We used Feynman parameters and performed the integrations involving the $\delta$-distribution last. We employed large language models (LLMs) for the drawing and evaluation of the two-loop diagrams. The two-loop integrals were performed with Opus 5.5 and Fable 5.1, and cross-checked against results obtained from Astra 6.2. The calculation was performed in both Feynman gauge and general covariant gauge. In addition, the cross-check with~\cite{Buccioni:2026mfg} was performed after our result was obtained, and any discrepancies were resolved with their revised version. For the integrals, a mix of Feynman-parameter representations, Mellin--Barnes techniques~\cite{Czakon:2005rk,Smirnov:2009up,Gluza:2007rt}, integration-by-parts reductions and differential equations has been used.

Combining all diagrams involving the Glauber Wilson line $\bm{G}_{1,2}$ in Figure~\ref{fig:qq_typeABC} then yields 
\begin{align}
  \Delta{ \bf{Sp}}_{q\to q}^{\mathrm{G}}={}&4\pi i\Big(\frac{\alpha_s}{4\pi}\Big)^2\Big(\frac{\mu^2}{-q_\perp^2}\Big)^{2\epsilon}\,\frac{g_s}{-q_\perp^2}
  \bigg\{-\frac{1}{\alpha}\biggl(\frac{\nu^2}{-q_\perp^2}\biggr)^{\!\alpha}\biggl(\frac{1}{\epsilon^2}-\zeta_2\biggr)
  \Big(N_c\,t^{d}\,t\Cdot\mathbf T_2+\frac12\,\mathbf T_2^{d}\Big)\,S(q)\nonumber\\
  &+\Big(\big[t^{d},t\Cdot\mathbf T_2\big]\,F_1^S+\big\{t^{d},t\Cdot\mathbf T_2\big\}\,F_2^S+\mathbf T_2^{d}\,F_3^S\Big)\,S(q)\nonumber\\
  &+\Big(\big[t^{d},t\Cdot\mathbf T_2\big]\,F_1^E+\big\{t^{d},t\Cdot\mathbf T_2\big\}\,F_2^E+\mathbf T_2^{d}\,F_3^E\Big)\,(q_\perp\!\cdot\varepsilon^*_\perp(q))\,u(p)\bigg\}
  +\mathcal O(\epsilon)+\mathcal O(\alpha)\,,
\label{eq:gen-ABC}
\end{align}
with $S(v)$ as in~\eqref{eq:definition_Sv}. As for the genuine diagram above, the \textrm{HypExp}~\cite{Huber:2005yg, Huber:2007dx} and HPL~\cite{Maitre:2005uu, Maitre:2007kp} packages were used to perform the expansions and simplifications. The different $F$ functions are given by
\begin{align}
  F_1^S={}&\frac{11 N_c}{8\,\epsilon^3}+\frac{1}{\epsilon^2}\Big[\frac{2 n_f-11 N_c}{6}+\frac{N_c^2-1}{N_c}\,\ln z\Big]+\frac{1}{\epsilon}\Big[-\frac{76 N_c^2-10 N_c n_f+9}{18 N_c}-\frac{19 N_c}{48}\,\pi^2\nonumber\\
  &\quad+\frac{N_c^2-1}{N_c}\,\ln z\,\ln(1-z)+\frac{N_c^2+1}{N_c}\,\mathrm{Li}_2(1-z)\Big]-\frac{229 N_c^2-28 N_c n_f+27}{27 N_c}\nonumber\\
  &\quad-\frac{N_c^2 z^2-22 N_c^2 z-N_c^2+4 N_c n_f z+z^2-1}{24 N_c z}\,\pi^2-\frac{14 N_c^2+3}{3 N_c}\,\zeta_3+\frac{N_c^2+1}{4 N_c}\,\ln z\nonumber\\
  &\quad-\frac{N_c^2+1}{2 N_c}\,\ln(1-z)-\frac{N_c^2-1}{6 N_c}\,\pi^2\ln z-\frac{\left(N_c^2+1\right) z}{8 N_c}\,\ln^2 z\nonumber\\
  &\quad-\frac{3 N_c^2 z^2+26 N_c^2 z+3 N_c^2-8 N_c n_f z+3 z^2+18 z+3}{12 N_c z}\,\mathrm{Li}_2(1-z)\nonumber\\
  &\quad+\frac{N_c^2+1}{2 N_c}\,\ln^2 z\,\ln(1-z)+\frac{N_c^2-1}{2 N_c}\,\ln z\,\ln^2(1-z)\nonumber\\
  &\quad+\frac{N_c^2+1}{N_c}\,\ln(1-z)\,\mathrm{Li}_2(1-z)+\frac{N_c^2+1}{N_c}\,\mathrm{Li}_3(z)+\frac{3 N_c^2+5}{N_c}\,\mathrm{Li}_3(1-z)\,,\\[1mm]
  F_2^S={}&\frac{3 N_c}{8\,\epsilon^3}-\frac{N_c}{16\,\epsilon}\,\pi^2+\frac{N_c^2 z^2+6 N_c^2 z+N_c^2+z^2-6 z+1}{24 N_c z}\,\pi^2-\frac{N_c^2+1}{N_c}\,\zeta_3+\frac{N_c^2+1}{4 N_c}\,\ln z\nonumber\\
  &\quad-\frac{N_c^2+1}{6 N_c}\,\pi^2\ln z+\frac{\left(N_c^2+1\right) z}{8 N_c}\,\ln^2 z-\frac{\left(N_c^2+1\right) (1-z) (z+1)}{4 N_c z}\,\mathrm{Li}_2(1-z)\nonumber\\
  &\quad+\frac{N_c^2+1}{2 N_c}\,\ln^2 z\,\ln(1-z)+\frac{N_c^2+1}{N_c}\,\ln z\,\mathrm{Li}_2(1-z)+\frac{N_c^2+1}{N_c}\,\mathrm{Li}_3(z)\,,\\[1mm]
  F_3^S={}&\frac{3}{8\,\epsilon^3}-\frac{1}{16\,\epsilon}\,\pi^2+\frac{1}{2}\,\pi^2\,,
\end{align}
and
\begin{align}
  F_1^E={}&-\frac{N_c^2+1}{N_c\,\epsilon}+\frac{5 N_c^2 z-21 N_c^2+4 N_c n_f z+9 z-21}{6 N_c}\nonumber\\
  &\quad+\frac{(1-z) \left(N_c^2 z^2+4 N_c^2 z+N_c^2+z^2-2 z+1\right)}{12 N_c z}\,\pi^2+\frac{\left(N_c^2+1\right) (z+1)}{2 N_c}\,\ln z\nonumber\\
  &\quad-\frac{N_c^2+1}{N_c}\,\ln(1-z)-\frac{z \left(N_c^2 z+3 N_c^2+z-3\right)}{4 N_c}\,\ln^2 z\nonumber\\
  &\quad-\frac{(z+1) \left(N_c^2 z^2+2 N_c^2 z+N_c^2+z^2-4 z+1\right)}{2 N_c z}\,\mathrm{Li}_2(1-z)\,,\\[1mm]
  F_2^E={}&-\frac{3 \left(N_c^2+1\right) (1-z)}{2 N_c}+\frac{(z+1) \left(N_c^2 z^2+2 N_c^2 z+N_c^2+z^2-4 z+1\right)}{12 N_c z}\,\pi^2\nonumber\\
  &\quad+\frac{\left(N_c^2+1\right) (1-z)}{2 N_c}\,\ln z+\frac{z \left(N_c^2 z+3 N_c^2+z-3\right)}{4 N_c}\,\ln^2 z\nonumber\\
  &\quad-\frac{(1-z) \left(N_c^2 z^2+4 N_c^2 z+N_c^2+z^2-2 z+1\right)}{2 N_c z}\,\mathrm{Li}_2(1-z)\,,\\[1mm]
  F_3^E={}&\frac{z+1}{2}\,\pi^2+\frac{3 z}{2}\,\ln^2 z-3 (1-z)\,\mathrm{Li}_2(1-z)\,,
\end{align}
where $N_c$ is the number of colors and $n_f$ the number of fermions. The factor 
$(\nu^2/(-q_\perp^2))^\alpha$ is kept along with the pole, whose unexpanded coefficient is $e^{2\gamma_E\epsilon}\,\Gamma(-\epsilon)^2\Gamma(1-\epsilon)\Gamma(1+2\epsilon)/\Gamma(1-3\epsilon)
=1/\epsilon^2-\zeta_2+\mathcal O(\epsilon)$ in both cases. 

Combining the genuine and the Wilson line Glauber contributions then gives the full result for the factorization-breaking part of the two-loop splitting amplitude
\begin{equation}\label{eq:finalRes}
     \Delta {\bf{Sp}}_{q\to q}^{(2)} =  \Delta{ \bf{Sp}}_{q\to q}^{\mathrm{gg}}+  \Delta{ \bf{Sp}}_{q\to q}^{\mathrm{G}}\,.
\end{equation}
After using color conservation, the $1/\alpha$-poles in the two parts exactly cancel, see~\eqref{eq:gen-qq} and a large logarithm $\ln (\nb\cdot q/|\vec{q}_\perp|)$ remains. An alternative SCET-based formalism for the all-order resummation of these logarithms was recently proposed in~\cite{Barcaro:2026dsd} which uses a non-analytic regulator and requires deformation of contours in order to prevent double counting.

As in the one-loop case, the full splitting amplitude is obtained by adding the crossed time-like two-loop result to~\eqref{eq:finalRes}. Converting our result to the helicity-space formalism we are in full agreement with the revised version of~\cite{Buccioni:2026mfg}, also for the $q\to g$, $g\to q$, and $g\to g$ channels. 
The ancillary files give results to all orders in $\epsilon$ for the factorization breaking part in all QCD splittings, along with results for $g\to g$ in $\mathcal{N}=4$ supersymmetric Yang--Mills (SYM) theory.

For SYM the additional gluino and scalar loops fully restore the symmetry between helicity configurations, for instance between $(+;--)$ and $(+;++)$, where the helicities refer to the parent, incoming gluon, and emitted outgoing gluon, respectively.  This is a consequence of supersymmetry: in $\mathcal N=4$ SYM, the Ward identities require the ratio of the loop to the tree amplitude to be the same for all helicity configurations of one parity sector with a non-vanishing tree amplitude, and the configurations whose tree level vanishes, such as $(+;-+)$, to vanish at every order.
In QCD, the symmetry is broken by the Lorentz structures beyond that of the tree, which enter the helicity configurations with different weights. We see the restoration explicitly: The gluino and scalar boxes can also contribute to the tripole, while the other matter diagrams only enter the dipole, and in both structures they cancel the helicity dependence of the gauge diagrams exactly, at every order in $\epsilon$. The jet-dependent ($n_j$-dependent) terms still only arise from the genuine graph; they are the same in QCD and $\mathcal N=4$ SYM and depend on the helicity configuration only through the parity sector. 

\section{Discussion and outlook}

In this paper, we have presented the first direct calculation of the factorization-violating terms in the two-loop space-like QCD splitting amplitudes. 
Rather than extracting the splitting amplitude by taking the collinear limit of a five-point amplitude, our result is computed from an operator matrix element in soft--collinear effective theory. The operator formulation provides insight into the structure of the factorization breaking and is directly applicable also to higher-multiplicity splittings, and to splittings involving multiple sectors of collinear partons.

Our calculation demonstrates that the formalism introduced in~\cite{Becher:2026kbr} provides a consistent and efficient treatment of Glauber modes within SCET, without the need for zero-bin subtractions and non-analytic regulators. Separating the contributions into diagrams with generalized Wilson lines, which arise as Glauber limits of collinear Wilson lines, and genuine Glauber diagrams yields a simple and systematic classification of factorization-breaking terms.  A central advantage of this approach is the substantial reduction in the number of contributing diagrams, since many of them are scaleless or vanish identically from the outset. At two-loop order only about $25$ diagrams are required per channel. The corresponding loop integrals are also considerably simpler than their full-QCD counterparts, as the Glauber gluon (or the Glauber limit of the collinear line) communicates with the rest of the process only through its transverse momentum. Our results fully agree with those reported in the revised version of~\cite{Buccioni:2026mfg}.

% The factorization breaking has two sources in our formalism: genuine Glauber contributions and Glauber limits of collinear Wilson lines. Both are only well defined with an additional analytic regulator. For the genuine Glauber integral, the regularization is needed in the soft sector, while it regularizes collinear integrations in the Glauber Wilson-line diagrams. While the divergences in the additional regulator cancel in the sum, they leave behind a rapidity logarithm.

An analytic regulator is needed to regularize rapidity divergences, but the associated poles cancel in the sum of the generalized Wilson-line diagrams and the genuine Glauber graphs, leaving behind a large rapidity logarithm. 
Such logarithms arise in many SCET applications and well-known methods to resum them exist~\cite{Becher:2010tm,Chiu:2011qc,Chiu:2012ir}. However, in lepton-collider observables, the rapidity divergences only arise in phase-space integrations~\cite{Becher:2011dz}. In contrast, the factorization-breaking rapidity divergences here arise in loop integrals, as in the case of forward scattering, see, e.g.,~\cite{Jantzen:2011nz,Rothstein:2016bsq}. Such factorization-breaking rapidity logarithms will arise in many hadron-collider observables, and their resummation is an open problem. Our analysis provides a first step toward the systematic resummation of such logarithms at the level of the cross section, as the results are presented to all orders in the dimensional regulator $\epsilon$ and in a form that permits a subsequent integration over the transverse momentum of the emitted particle. This constitutes a substantial part of the ingredients needed for the study of factorization breaking in the single-emission terms. The remaining double-emission contributions, involving either two collinear emissions or one collinear and one soft emission, are considerably simpler than those discussed here. While double-soft emissions also involve additional phases, these are not factorization breaking.

As shown in~\cite{Banfi:2025mra,Becher:2026kbr}, the replacement
$\bm{T}_P^2 = (\bm{T}_1 + \bm{T}_i)^2 = C_P$ for a parent parton $P$ that
splits into daughters $1$ and $i$ in space-like kinematics must be used with care, since subsequent Glauber phases can invalidate it at higher loop orders.
This is a consequence of the breakdown of color coherence. For the extraction of two-loop
splitting functions, this subtlety does not yet play a role, and the above identification is also not necessary to ensure the cancellation of the poles in the analytic regulator. However, when using our results for the resummation of rapidity logarithms, the replacement cannot be applied to simplify the color structure.

Substantial progress has been made toward the systematic identification of facet and hidden regions~\cite{Jones:2024mfg,Ma:2026pjx,Gardi:2026mcx}. Once the relevant regions are identified, the factorization-breaking terms can be analyzed very efficiently within our formalism. Taking the collinear limit before performing the loop integration, rather than expanding full amplitudes, considerably simplifies the computation, as demonstrated here at two-loop order.
This brings the corresponding factorization-breaking terms at three-loop order within reach. More broadly, it turns the breakdown of strict collinear factorization from an unexpected feature, to be extracted from the collinear limits of full amplitudes, into a quantity that can be understood, computed, and ultimately resummed directly from operator matrix elements within effective field theory.

\newpage

\subsection*{Acknowledgments}

We would like to thank Federico Buccioni for his invaluable help with the comparison to their result \cite{Buccioni:2026mfg} and comments on the manuscript. We furthermore thank Andrea Ferroglia, Einan Gardi and Yao Ma for discussions.
This research has received funding from the European Research Council (ERC) under the European Union’s Horizon 2022 Research and Innovation Program (ERC Advanced Grant agreement No.~101097780, EFT4jets) and from the Swiss National Science Foundation (SNF) under grant 200021\_219377. The work reported here was also supported by the Clusters of Excellence \emph{PRISMA${}^{++}$} (EXC 2118/2, Project ID 390831469) funded by the German Research Foundation (DFG) within the Germany Excellence Strategy. DS was funded under the Swiss National Science Foundation Postdoc.mobility grant Nr. P500-2\_239446.
TB, MN and DS thank the Erwin--Schrödinger International Institute for Mathematics and Physics at the University of Vienna for hospitality and partial support.
Views and opinions expressed in this work are those of the authors only and do not necessarily reflect those of the European Union or the European Research Council Executive Agency. Neither the European Union nor the granting authority can be held responsible for them. 

\pdfbookmark[1]{References}{Refs}
\bibliography{refs.bib}

\providecommand{\href}[2]{#2}\begingroup\raggedright\begin{thebibliography}{10}

\bibitem{Collins:1985ue}
J.C.~Collins, D.E.~Soper and G.F.~Sterman, \emph{{Factorization for Short Distance Hadron--Hadron Scattering}}, \href{https://doi.org/10.1016/0550-3213(85)90565-6}{\emph{Nucl. Phys. B} {\bfseries 261} (1985) 104}.

\bibitem{Collins:1988ig}
J.C.~Collins, D.E.~Soper and G.F.~Sterman, \emph{{Soft Gluons and Factorization}}, \href{https://doi.org/10.1016/0550-3213(88)90130-7}{\emph{Nucl. Phys. B} {\bfseries 308} (1988) 833}.

\bibitem{Bern:1995ix}
Z.~Bern and G.~Chalmers, \emph{{Factorization in one-loop gauge theory}}, \href{https://doi.org/10.1016/0550-3213(95)00226-I}{\emph{Nucl. Phys. B} {\bfseries 447} (1995) 465} [\href{https://arxiv.org/abs/hep-ph/9503236}{{\ttfamily hep-ph/9503236}}].

\bibitem{Catani:1998nv}
S.~Catani and M.~Grazzini, \emph{{Collinear factorization and splitting functions for next-to-next-to-leading order QCD calculations}}, \href{https://doi.org/10.1016/S0370-2693(98)01513-5}{\emph{Phys. Lett. B} {\bfseries 446} (1999) 143} [\href{https://arxiv.org/abs/hep-ph/9810389}{{\ttfamily hep-ph/9810389}}].

\bibitem{Kosower:1999xi}
D.A.~Kosower, \emph{{All-order collinear behavior in gauge theories}}, \href{https://doi.org/10.1016/S0550-3213(99)00251-5}{\emph{Nucl. Phys. B} {\bfseries 552} (1999) 319} [\href{https://arxiv.org/abs/hep-ph/9901201}{{\ttfamily hep-ph/9901201}}].

\bibitem{Bern:2004cz}
Z.~Bern, L.J.~Dixon and D.A.~Kosower, \emph{{Two-loop $g\to gg$ splitting amplitudes in QCD}}, \href{https://doi.org/10.1088/1126-6708/2004/08/012}{\emph{JHEP} {\bfseries 08} (2004) 012} [\href{https://arxiv.org/abs/hep-ph/0404293}{{\ttfamily hep-ph/0404293}}].

\bibitem{Feige:2014wja}
I.~Feige and M.D.~Schwartz, \emph{{Hard-Soft-Collinear Factorization to All Orders}}, \href{https://doi.org/10.1103/PhysRevD.90.105020}{\emph{Phys. Rev. D} {\bfseries 90} (2014) 105020} [\href{https://arxiv.org/abs/1403.6472}{{\ttfamily 1403.6472}}].

\bibitem{Guan:2024hlf}
X.~Guan, F.~Herzog, Y.~Ma, B.~Mistlberger and A.~Suresh, \emph{{Splitting amplitudes at N$^{3}$LO in QCD}}, \href{https://doi.org/10.1007/JHEP01(2025)090}{\emph{JHEP} {\bfseries 01} (2025) 090} [\href{https://arxiv.org/abs/2408.03019}{{\ttfamily 2408.03019}}].

\bibitem{Duhr:2025cye}
C.~Duhr, E.~Gardi, S.~Jaskiewicz, J.~L{\"u}bken and L.~Vernazza, \emph{{Infrared singularities and the collinear limits of multi-leg scattering amplitudes}}, \href{https://doi.org/10.1007/JHEP02(2026)173}{\emph{JHEP} {\bfseries 02} (2026) 173} [\href{https://arxiv.org/abs/2507.21854}{{\ttfamily 2507.21854}}].

\bibitem{Aybat:2008ct}
S.M.~Aybat and G.F.~Sterman, \emph{{Soft-Gluon Cancellation, Phases and Factorization with Initial-State Partons}}, \href{https://doi.org/10.1016/j.physletb.2008.11.050}{\emph{Phys. Lett. B} {\bfseries 671} (2009) 46} [\href{https://arxiv.org/abs/0811.0246}{{\ttfamily 0811.0246}}].

\bibitem{Bauer:2001yt}
C.W.~Bauer, D.~Pirjol and I.W.~Stewart, \emph{{Soft-collinear factorization in effective field theory}}, \href{https://doi.org/10.1103/PhysRevD.65.054022}{\emph{Phys. Rev. D} {\bfseries 65} (2002) 054022} [\href{https://arxiv.org/abs/hep-ph/0109045}{{\ttfamily hep-ph/0109045}}].

\bibitem{Bauer:2002nz}
C.W.~Bauer, S.~Fleming, D.~Pirjol, I.Z.~Rothstein and I.W.~Stewart, \emph{{Hard scattering factorization from effective field theory}}, \href{https://doi.org/10.1103/PhysRevD.66.014017}{\emph{Phys. Rev. D} {\bfseries 66} (2002) 014017} [\href{https://arxiv.org/abs/hep-ph/0202088}{{\ttfamily hep-ph/0202088}}].

\bibitem{Beneke:2002ph}
M.~Beneke, A.P.~Chapovsky, M.~Diehl and T.~Feldmann, \emph{{Soft-collinear effective theory and heavy-to-light currents beyond leading power}}, \href{https://doi.org/10.1016/S0550-3213(02)00687-9}{\emph{Nucl. Phys. B} {\bfseries 643} (2002) 431} [\href{https://arxiv.org/abs/hep-ph/0206152}{{\ttfamily hep-ph/0206152}}].

\bibitem{Beneke:2002ni}
M.~Beneke and T.~Feldmann, \emph{{Multipole-expanded soft-collinear effective theory with non-Abelian gauge symmetry}}, \href{https://doi.org/10.1016/S0370-2693(02)03204-5}{\emph{Phys. Lett. B} {\bfseries 553} (2003) 267} [\href{https://arxiv.org/abs/hep-ph/0211358}{{\ttfamily hep-ph/0211358}}].

\bibitem{Hager:2026gwp}
P.~Hager and D.~Schwienbacher, \emph{{Concerning Factorization at Lepton Colliders}},  \href{https://arxiv.org/abs/2611.26026}{{\ttfamily 2611.26026}}.

\bibitem{Catani:2011st}
S.~Catani, D.~de~Florian and G.~Rodrigo, \emph{{Space-like (versus time-like) collinear limits in QCD: Is factorization violated?}}, \href{https://doi.org/10.1007/JHEP07(2012)026}{\emph{JHEP} {\bfseries 07} (2012) 026} [\href{https://arxiv.org/abs/1112.4405}{{\ttfamily 1112.4405}}].

\bibitem{Forshaw:2012bi}
J.R.~Forshaw, M.H.~Seymour and A.~Siodmok, \emph{{On the Breaking of Collinear Factorization in QCD}}, \href{https://doi.org/10.1007/JHEP11(2012)066}{\emph{JHEP} {\bfseries 11} (2012) 066} [\href{https://arxiv.org/abs/1206.6363}{{\ttfamily 1206.6363}}].

\bibitem{Buccioni:2026mfg}
F.~Buccioni, H.~Fang and K.~Yan, \emph{{Two-Loop Spacelike Splitting Amplitudes in Full-Color QCD}},  \href{https://arxiv.org/abs/2603.27123}{{\ttfamily 2603.27123}}.

\bibitem{Forshaw:2006fk}
J.R.~Forshaw, A.~Kyrieleis and M.H.~Seymour, \emph{{Super-leading logarithms in non-global observables in QCD?}}, \href{https://doi.org/10.1088/1126-6708/2006/08/059}{\emph{JHEP} {\bfseries 08} (2006) 059} [\href{https://arxiv.org/abs/hep-ph/0604094}{{\ttfamily hep-ph/0604094}}].

\bibitem{Forshaw:2008cq}
J.R.~Forshaw, A.~Kyrieleis and M.H.~Seymour, \emph{{Super-leading logarithms in non-global observables in QCD: Colour basis independent calculation}}, \href{https://doi.org/10.1088/1126-6708/2008/09/128}{\emph{JHEP} {\bfseries 09} (2008) 128} [\href{https://arxiv.org/abs/0808.1269}{{\ttfamily 0808.1269}}].

\bibitem{Becher:2021zkk}
T.~Becher, M.~Neubert and D.Y.~Shao, \emph{{Resummation of Super-Leading Logarithms}}, \href{https://doi.org/10.1103/PhysRevLett.127.212002}{\emph{Phys. Rev. Lett.} {\bfseries 127} (2021) 212002} [\href{https://arxiv.org/abs/2107.01212}{{\ttfamily 2107.01212}}].

\bibitem{Becher:2023mtx}
T.~Becher, M.~Neubert, D.Y.~Shao and M.~Stillger, \emph{{Factorization of non-global LHC observables and resummation of super-leading logarithms}}, \href{https://doi.org/10.1007/JHEP12(2023)116}{\emph{JHEP} {\bfseries 12} (2023) 116} [\href{https://arxiv.org/abs/2307.06359}{{\ttfamily 2307.06359}}].

\bibitem{Dasgupta:2025cgl}
M.~Dasgupta, A.~Fraley, P.F.~Monni and S.~Nabeebaccus, \emph{{Uncharted Logarithmic Structures in QCD Transverse-Energy Flow}}, \href{https://doi.org/10.1103/6bv2-ybsg}{\emph{Phys. Rev. Lett.} {\bfseries 137} (2026) 111906} [\href{https://arxiv.org/abs/2511.14681}{{\ttfamily 2511.14681}}].

\bibitem{Schalch:2026xxk}
N.~Schalch, \emph{{A First Glimpse at Super-Leading Logarithms in Monte Carlo Evolution}},  \href{https://arxiv.org/abs/2609.34984}{{\ttfamily 2609.34984}}.

\bibitem{Dasgupta:2026mlm}
M.~Dasgupta, A.~Fraley, P.F.~Monni and S.~Nabeebaccus, \emph{{A new angle on coherence-violating logarithms in color-singlet processes}},  \href{https://arxiv.org/abs/2611.21763}{{\ttfamily 2611.21763}}.

\bibitem{Becher:2025igg}
T.~Becher, P.~Hager, S.~Jaskiewicz, M.~Neubert and D.~Schwienbacher, \emph{{Low-energy theory of jet processes and PDF factorization}}, \href{https://doi.org/10.1007/JHEP01(2026)024}{\emph{JHEP} {\bfseries 01} (2026) 024} [\href{https://arxiv.org/abs/2509.07082}{{\ttfamily 2509.07082}}].

\bibitem{Banfi:2025mra}
A.~Banfi, J.R.~Forshaw and J.~Holguin, \emph{{One-Jettiness Distribution Contains Super-Super-Leading Logarithms}}, \href{https://doi.org/10.1103/flv7-ksvf}{\emph{Phys. Rev. Lett.} {\bfseries 136} (2026) 221901} [\href{https://arxiv.org/abs/2511.11799}{{\ttfamily 2511.11799}}].

\bibitem{Becher:2026kbr}
T.~Becher, P.~Hager, M.~Neubert and D.~Schwienbacher, \emph{{Factorization beyond Coherence}}, \href{https://doi.org/10.1103/q3m4-bcpl}{\emph{Phys. Rev. Lett.} {\bfseries 137} (2026) 121902} [\href{https://arxiv.org/abs/2603.12383}{{\ttfamily 2603.12383}}].

\bibitem{Banfi:2010xy}
A.~Banfi, G.P.~Salam and G.~Zanderighi, \emph{{Phenomenology of event shapes at hadron colliders}}, \href{https://doi.org/10.1007/JHEP06(2010)038}{\emph{JHEP} {\bfseries 06} (2010) 038} [\href{https://arxiv.org/abs/1001.4082}{{\ttfamily 1001.4082}}].

\bibitem{Forshaw:2021fxs}
J.R.~Forshaw and J.~Holguin, \emph{{Coulomb gluons will generally destroy coherence}}, \href{https://doi.org/10.1007/JHEP12(2021)084}{\emph{JHEP} {\bfseries 12} (2021) 084} [\href{https://arxiv.org/abs/2109.03665}{{\ttfamily 2109.03665}}].

\bibitem{Becher:2024kmk}
T.~Becher, P.~Hager, S.~Jaskiewicz, M.~Neubert and D.~Schwienbacher, \emph{{Factorization Restoration through Glauber Gluons}}, \href{https://doi.org/10.1103/PhysRevLett.134.061901}{\emph{Phys. Rev. Lett.} {\bfseries 134} (2025) 061901} [\href{https://arxiv.org/abs/2408.10308}{{\ttfamily 2408.10308}}].

\bibitem{Henn:2024qjq}
J.~Henn, R.~Ma, Y.~Xu, K.~Yan, Y.~Zhang and H.X.~Zhu, \emph{{Two-loop spacelike splitting amplitude for $\mathcal{N}=4$ Super-Yang-Mills theory}}, \href{https://doi.org/10.1103/5qrc-4vq1}{\emph{Phys. Rev. D} {\bfseries 112} (2025) 076003} [\href{https://arxiv.org/abs/2406.14604}{{\ttfamily 2406.14604}}].

\bibitem{Schwartz:2017nmr}
M.D.~Schwartz, K.~Yan and H.X.~Zhu, \emph{{Collinear factorization violation and effective field theory}}, \href{https://doi.org/10.1103/PhysRevD.96.056005}{\emph{Phys. Rev. D} {\bfseries 96} (2017) 056005} [\href{https://arxiv.org/abs/1703.08572}{{\ttfamily 1703.08572}}].

\bibitem{Rothstein:2016bsq}
I.Z.~Rothstein and I.W.~Stewart, \emph{{An Effective Field Theory for Forward Scattering and Factorization Violation}}, \href{https://doi.org/10.1007/JHEP08(2016)025}{\emph{JHEP} {\bfseries 08} (2016) 025} [\href{https://arxiv.org/abs/1601.04695}{{\ttfamily 1601.04695}}].

\bibitem{Barcaro:2026dsd}
D.~Barcaro, A.~Gao, J.R.~Gaunt and A.~Pathak, \emph{{Collinear Factorization Violation and Reggeization}},  \href{https://arxiv.org/abs/2607.14259}{{\ttfamily 2607.14259}}.

\bibitem{Beneke:1997zp}
M.~Beneke and V.A.~Smirnov, \emph{{Asymptotic expansion of Feynman integrals near threshold}}, \href{https://doi.org/10.1016/S0550-3213(98)00138-2}{\emph{Nucl. Phys. B} {\bfseries 522} (1998) 321} [\href{https://arxiv.org/abs/hep-ph/9711391}{{\ttfamily hep-ph/9711391}}].

\bibitem{Jantzen:2011nz}
B.~Jantzen, \emph{{Foundation and generalization of the expansion by regions}}, \href{https://doi.org/10.1007/JHEP12(2011)076}{\emph{JHEP} {\bfseries 12} (2011) 076} [\href{https://arxiv.org/abs/1111.2589}{{\ttfamily 1111.2589}}].

\bibitem{Jantzen:2012mw}
B.~Jantzen, A.V.~Smirnov and V.A.~Smirnov, \emph{{Expansion by regions: revealing potential and Glauber regions automatically}}, \href{https://doi.org/10.1140/epjc/s10052-012-2139-2}{\emph{Eur. Phys. J. C} {\bfseries 72} (2012) 2139} [\href{https://arxiv.org/abs/1206.0546}{{\ttfamily 1206.0546}}].

\bibitem{Gardi:2026mcx}
E.~Gardi, \emph{{Hidden Region Finder: asymptotic expansions of Feynman integrals in Minkowski space}},  \href{https://arxiv.org/abs/2609.29442}{{\ttfamily 2609.29442}}.

\bibitem{Lee:2013hzt}
R.N.~Lee and A.A.~Pomeransky, \emph{{Critical points and number of master integrals}}, \href{https://doi.org/10.1007/JHEP11(2013)165}{\emph{JHEP} {\bfseries 11} (2013) 165} [\href{https://arxiv.org/abs/1308.6676}{{\ttfamily 1308.6676}}].

\bibitem{Pak:2010pt}
A.~Pak and A.~Smirnov, \emph{{Geometric approach to asymptotic expansion of Feynman integrals}}, \href{https://doi.org/10.1140/epjc/s10052-011-1626-1}{\emph{Eur. Phys. J. C} {\bfseries 71} (2011) 1626} [\href{https://arxiv.org/abs/1011.4863}{{\ttfamily 1011.4863}}].

\bibitem{Heinrich:2021dbf}
G.~Heinrich, S.~Jahn, S.P.~Jones, M.~Kerner, F.~Langer, V.~Magerya et~al., \emph{{Expansion by regions with pySecDec}}, \href{https://doi.org/10.1016/j.cpc.2021.108267}{\emph{Comput. Phys. Commun.} {\bfseries 273} (2022) 108267} [\href{https://arxiv.org/abs/2108.10807}{{\ttfamily 2108.10807}}].

\bibitem{Ma:2023hrt}
Y.~Ma, \emph{{Identifying regions in wide-angle scattering via graph-theoretical approaches}}, \href{https://doi.org/10.1007/JHEP09(2024)197}{\emph{JHEP} {\bfseries 09} (2024) 197} [\href{https://arxiv.org/abs/2312.14012}{{\ttfamily 2312.14012}}].

\bibitem{Gardi:2024axt}
E.~Gardi, F.~Herzog, S.~Jones and Y.~Ma, \emph{{Dissecting polytopes: Landau singularities and asymptotic expansions in 2 {\textrightarrow} 2 scattering}}, \href{https://doi.org/10.1007/JHEP08(2024)127}{\emph{JHEP} {\bfseries 08} (2024) 127} [\href{https://arxiv.org/abs/2407.13738}{{\ttfamily 2407.13738}}].

\bibitem{Ma:2026pjx}
Y.~Ma, \emph{{All-order prescription for facet regions in massless wide-angle scattering}},  \href{https://arxiv.org/abs/2601.22144}{{\ttfamily 2601.22144}}.

\bibitem{Chen:2026dnj}
W.~Chen, E.~Gardi, R.~Ma, Y.~Ma, Y.~Zhang and Z.~Zhu, \emph{{Spacelike-Collinear Scattering by the Method of Regions}},  \href{https://arxiv.org/abs/2607.15126}{{\ttfamily 2607.15126}}.

\bibitem{Becher:2009cu}
T.~Becher and M.~Neubert, \emph{{Infrared singularities of scattering amplitudes in perturbative QCD}}, \href{https://doi.org/10.1103/PhysRevLett.102.162001}{\emph{Phys. Rev. Lett.} {\bfseries 102} (2009) 162001} [\href{https://arxiv.org/abs/0901.0722}{{\ttfamily 0901.0722}}].

\bibitem{Becher:2009qa}
T.~Becher and M.~Neubert, \emph{{On the Structure of Infrared Singularities of Gauge-Theory Amplitudes}}, \href{https://doi.org/10.1088/1126-6708/2009/06/081}{\emph{JHEP} {\bfseries 06} (2009) 081} [\href{https://arxiv.org/abs/0903.1126}{{\ttfamily 0903.1126}}].

\bibitem{Schnubel:2026gee}
M.~Schnubel, J.~Schoenleber and R.~Szafron, \emph{{The fate of ultra-collinear modes in on-shell massive Sudakov form factors}}, \href{https://doi.org/10.1007/JHEP09(2026)221}{\emph{JHEP} {\bfseries 09} (2026) 221} [\href{https://arxiv.org/abs/2604.02859}{{\ttfamily 2604.02859}}].

\bibitem{Gao:2024qsg}
A.~Gao, I.~Moult, S.~Raman, G.~Ridgway and I.W.~Stewart, \emph{{A collinear perspective on the Regge limit}}, \href{https://doi.org/10.1007/JHEP05(2024)328}{\emph{JHEP} {\bfseries 05} (2024) 328} [\href{https://arxiv.org/abs/2401.00931}{{\ttfamily 2401.00931}}].

\bibitem{Shtabovenko:2016sxi}
V.~Shtabovenko, R.~Mertig and F.~Orellana, \emph{{New Developments in FeynCalc 9.0}}, \href{https://doi.org/10.1016/j.cpc.2016.06.008}{\emph{Comput. Phys. Commun.} {\bfseries 207} (2016) 432} [\href{https://arxiv.org/abs/1601.01167}{{\ttfamily 1601.01167}}].

\bibitem{Shtabovenko:2020gxv}
V.~Shtabovenko, R.~Mertig and F.~Orellana, \emph{{FeynCalc 9.3: New features and improvements}}, \href{https://doi.org/10.1016/j.cpc.2020.107478}{\emph{Comput. Phys. Commun.} {\bfseries 256} (2020) 107478} [\href{https://arxiv.org/abs/2001.04407}{{\ttfamily 2001.04407}}].

\bibitem{Shtabovenko:2023idz}
V.~Shtabovenko, R.~Mertig and F.~Orellana, \emph{{FeynCalc 10: Do multiloop integrals dream of computer codes?}}, \href{https://doi.org/10.1016/j.cpc.2024.109357}{\emph{Comput. Phys. Commun.} {\bfseries 306} (2025) 109357} [\href{https://arxiv.org/abs/2312.14089}{{\ttfamily 2312.14089}}].

\bibitem{Czakon:2005rk}
M.~Czakon, \emph{{Automatized analytic continuation of Mellin-Barnes integrals}}, \href{https://doi.org/10.1016/j.cpc.2006.07.002}{\emph{Comput. Phys. Commun.} {\bfseries 175} (2006) 559} [\href{https://arxiv.org/abs/hep-ph/0511200}{{\ttfamily hep-ph/0511200}}].

\bibitem{Smirnov:2009up}
A.V.~Smirnov and V.A.~Smirnov, \emph{{On the Resolution of Singularities of Multiple Mellin-Barnes Integrals}}, \href{https://doi.org/10.1140/epjc/s10052-009-1039-6}{\emph{Eur. Phys. J. C} {\bfseries 62} (2009) 445} [\href{https://arxiv.org/abs/0901.0386}{{\ttfamily 0901.0386}}].

\bibitem{Gluza:2007rt}
J.~Gluza, K.~Kajda and T.~Riemann, \emph{{AMBRE---a Mathematica package for the construction of Mellin-Barnes representations for Feynman integrals}}, \href{https://doi.org/10.1016/j.cpc.2007.07.001}{\emph{Comput. Phys. Commun.} {\bfseries 177} (2007) 879} [\href{https://arxiv.org/abs/0704.2423}{{\ttfamily 0704.2423}}].

\bibitem{Huber:2005yg}
T.~Huber and D.~Ma{\^\i}tre, \emph{{HypExp, a Mathematica package for expanding hypergeometric functions around integer-valued parameters}}, \href{https://doi.org/10.1016/j.cpc.2006.01.007}{\emph{Comput. Phys. Commun.} {\bfseries 175} (2006) 122} [\href{https://arxiv.org/abs/hep-ph/0507094}{{\ttfamily hep-ph/0507094}}].

\bibitem{Huber:2007dx}
T.~Huber and D.~Ma{\^\i}tre, \emph{{HypExp 2, Expanding hypergeometric functions about half-integer parameters}}, \href{https://doi.org/10.1016/j.cpc.2007.12.008}{\emph{Comput. Phys. Commun.} {\bfseries 178} (2008) 755} [\href{https://arxiv.org/abs/0708.2443}{{\ttfamily 0708.2443}}].

\bibitem{Maitre:2005uu}
D.~Ma{\^\i}tre, \emph{{HPL, a Mathematica implementation of the harmonic polylogarithms}}, \href{https://doi.org/10.1016/j.cpc.2005.10.008}{\emph{Comput. Phys. Commun.} {\bfseries 174} (2006) 222} [\href{https://arxiv.org/abs/hep-ph/0507152}{{\ttfamily hep-ph/0507152}}].

\bibitem{Maitre:2007kp}
D.~Ma{\^\i}tre, \emph{{Extension of HPL to complex arguments}}, \href{https://doi.org/10.1016/j.cpc.2011.11.015}{\emph{Comput. Phys. Commun.} {\bfseries 183} (2012) 846} [\href{https://arxiv.org/abs/hep-ph/0703052}{{\ttfamily hep-ph/0703052}}].

\bibitem{Becher:2010tm}
T.~Becher and M.~Neubert, \emph{{Drell-Yan Production at Small $q_T$, Transverse Parton Distributions and the Collinear Anomaly}}, \href{https://doi.org/10.1140/epjc/s10052-011-1665-7}{\emph{Eur. Phys. J. C} {\bfseries 71} (2011) 1665} [\href{https://arxiv.org/abs/1007.4005}{{\ttfamily 1007.4005}}].

\bibitem{Chiu:2011qc}
J.-y.~Chiu, A.~Jain, D.~Neill and I.Z.~Rothstein, \emph{{The Rapidity Renormalization Group}}, \href{https://doi.org/10.1103/PhysRevLett.108.151601}{\emph{Phys. Rev. Lett.} {\bfseries 108} (2012) 151601} [\href{https://arxiv.org/abs/1104.0881}{{\ttfamily 1104.0881}}].

\bibitem{Chiu:2012ir}
J.-y.~Chiu, A.~Jain, D.~Neill and I.Z.~Rothstein, \emph{{A Formalism for the Systematic Treatment of Rapidity Logarithms in Quantum Field Theory}}, \href{https://doi.org/10.1007/JHEP05(2012)084}{\emph{JHEP} {\bfseries 05} (2012) 084} [\href{https://arxiv.org/abs/1202.0814}{{\ttfamily 1202.0814}}].

\bibitem{Becher:2011dz}
T.~Becher and G.~Bell, \emph{{Analytic Regularization in Soft-Collinear Effective Theory}}, \href{https://doi.org/10.1016/j.physletb.2012.05.016}{\emph{Phys. Lett. B} {\bfseries 713} (2012) 41} [\href{https://arxiv.org/abs/1112.3907}{{\ttfamily 1112.3907}}].

\bibitem{Jones:2024mfg}
S.~Jones, E.~Gardi, F.~Herzog and Y.~Ma, \emph{{Revealing Hidden Regions in Wide-Angle and Forward Scattering}}, \href{https://doi.org/10.22323/1.467.0032}{\emph{PoS} {\bfseries LL2024} (2024) 032} [\href{https://arxiv.org/abs/2407.17158}{{\ttfamily 2407.17158}}].

\end{thebibliography}\endgroup

\end{document}